\documentclass[fleqn,usenatbib]{mnras}

\usepackage{newtxtext,newtxmath}
\usepackage{float}
\usepackage[T1]{fontenc}
\usepackage{orcidlink}
\usepackage{soul}

\DeclareRobustCommand{\VAN}[3]{#2}
\let\VANthebibliography\thebibliography
\def\thebibliography{\DeclareRobustCommand{\VAN}[3]{##3}\VANthebibliography}

\usepackage{graphicx}	% Including figure files
\usepackage{amsmath}	% Advanced maths commands
\usepackage[normalem]{ulem}
\definecolor{orange}{rgb}{1.0, 0.65, 0.0}
\definecolor{applegreen}{rgb}{0.55, 0.71, 0.0}
\definecolor{seagreen}{rgb}{0.125,0.698,0.667}

\title[Multi-tracer filament properties]{Properties of filaments traced by galaxies, gas, and dark matter}

\author[Jinzhi Shen et al.]{
Jinzhi Shen\orcidlink{0000-0002-6780-9678},$^{1}$
Rita Tojeiro\orcidlink{0000-0001-5191-2286},$^{1}$\thanks{E-mail: rmftr@st-andrews.ac.uk}
Katarina Kraljic\orcidlink{0000-0001-6180-0245}$^{2}$
\\
$^{1}$University of St Andrews, School of Physics and Astronomy, North Haugh, St Andrews, KY16 9SS, United Kingdom\\
$^{2}$Observatoire Astronomique de Strasbourg, Université de Strasbourg, CNRS, UMR 7550, F-67000 Strasbourg, France
}

\date{Accepted XXX. Received YYY; in original form ZZZ}

\pubyear{\the\year{}}

\begin{document}
\label{firstpage}
\pagerange{\pageref{firstpage}--\pageref{lastpage}}
\maketitle

% Abstract of the paper
\begin{abstract}
Observationally, filaments are typically identified through the spatial distribution of galaxies. High resolution simulations enable the use of multiple tracers to characterize filamentary structures.
Using the TNG50-1 simulation, we identify filaments traced by galaxies, dark matter (DM), and gas with the \texttt{DisPerSE} algorithm, and investigate how filament properties and galaxy properties depend on the adopted tracer. 
We investigate filament radial profiles under different cut thresholds, grid resolutions, and smoothing scales, and study their variation near node, saddle, and in between regions. 
We find that gas filaments are more extended than DM filaments, and radial profiles vary significantly across different regions of filaments. 
We further develop a matching scheme for three filament populations, and find that matched filaments across all tracers are systematically denser and wider.
Our critical-point-based matching is limited when it comes to matching galaxy filaments to other tracers. Matching subhalo and DM/gas filaments is more successful, suggesting that galaxy-based networks may not fully capture the underlying DM/gas large-scale filamentary structure.
This is further evidenced by the fact that the impact of filaments on galaxies depends on the adopted tracer. Specifically, the star formation rate (SFR) and gas/stellar metallicity exhibit reversed environmental trends: closer proximity to DM/gas filaments correlates with higher SFR and lower metallicity, whereas the opposite behavior occurs near galaxy filaments in both simulations and observations. 
Overall, DM and gas filaments play distinct roles relative to galaxy filaments in shaping galaxy properties.
\end{abstract}

\begin{keywords}
methods: numerical -- cosmology: large-scale structure of Universe -- galaxies: evolution
\end{keywords}

%%%%%%%%%%%%%%%%%%%%%%%%%%%%%%%%%%%%%%%%%%%%%%%%%%

%%%%%%%%%%%%%%%%% BODY OF PAPER %%%%%%%%%%%%%%%%%%
\section{Introduction}
On megaparsec scales, galaxies and matter show an intricate web-like distribution known as the cosmic web \citep[e.g.][]{bond+1996, Springel+2006}, which is typically described as a hierarchical network composed of voids, walls, filaments, and nodes \citep[e.g.][]{bond+1996, Springel+2006}.
Among these structures, filaments contain nearly half of the mass in the Universe while occupying only a small fraction of its volume \citep[e.g.][]{Cautun+2013, Haider+2016, Veena+2019}. 
In recent years, attention has increasingly shifted from galaxy clusters to the filaments that connect them, as they play a fundamental role in regulating the growth of DM haloes and shaping galaxy properties \citep[e.g.][]{Alpaslan+2016,Malavasi+2017,Kraljic+2018,Laigle+2018,Sarron+2019,Bulichi+2024}, while also providing important clues for resolving the ``missing baryon'' problem \citep[e.g.][]{Dave+2001, Shull+2012, Tuominen+2021}.

Galaxies form and evolve within DM haloes, whose growth and assembly are influenced by the surrounding large-scale environment, particularly the filamentary structures of the cosmic web.
Filaments play a dual role in regulating halo growth: they can serve as conduits that feed materials into haloes, while also potentially acting as stalling agents that prevent accretion and suppress halo growth \citep{Hahn+2009, Borzyszkowski+2017}. 
As a result, the properties of galaxies hosted by these haloes can be indirectly affected through variations in their halo assembly histories. Moreover, filaments can also influence galaxies directly through environmental processes, such as regulating gas accretion, inducing tidal effects, and causing cosmic web stripping \citep[e.g.][]{Hoosain+2024,Codis+2012,Kane+2024,Benitez+2013,Benavides+2025}.
Galaxies residing in or near filaments exhibit systematic differences in their properties compared to those in lower density environments. 
Observations and simulations have shown that galaxy properties, including stellar mass, SFR, metallicity, and quenching efficiency, depend on their proximity to filaments \citep[e.g.][]{Kraljic+2018,Winkel+2021,Donnan+2022,Kane+2024,Zakharova+2024,Bulichi+2024}. 
In general, galaxies located closer to filaments tend to have higher stellar masses, redder colors, lower SFRs, and higher metallicities than those farther away. 
Up to now, most observational studies identify filaments from the discrete galaxy distribution. As galaxies provide a sparse and biased tracer of the underlying matter density field, the resulting filament network may not fully represent the filamentary structures traced by DM and gas. Consequently, it remains unclear to what extent the inferred galaxy-filament relations depend on the adopted filament tracer. 

This uncertainty is further compounded by the intrinsic diversity of filaments, which span a wide range of densities, widths, and physical environments. 
Cosmological simulations provide deeper insights into the multi-scale structure of the filamentary network.
Cosmic filaments are the largest known structures in the Universe, forming the skeleton of the cosmic web. They connect massive galaxy clusters and harbor galaxies as well as small groups \citep[e.g.][]{bond+1996,Tempel+2014,Libeskind+2018}.
Beyond these immense structures, simulations and observations have uncovered a rich network of small-scale filamentary streams, with widths down to a few kiloparsecs, that fuel individual galaxies with cold, dense material necessary for star formation \citep[e.g.][]{Keres+2005,Dekel+2009,Danovich+2012,Espinosa+2023}. 
These thin filaments, or filamentary streams, are expected to have a strong impact on the properties and evolution of galaxies residing within or close to them \citep[e.g.][]{Zabl+2019, Ramsoy+2021, Espinosa+2023}.
Remarkably, these small-scale filaments can even be found within void regions \citep{Alpaslan+2014}. This is because DM in non-virialized regions remain gravitationally unstable, continuing to collapse and form structure. Therefore, underdense regions also contain plentiful structures in the form of filaments and haloes. 
The multiscale nature of filaments and their role in regulating matter flow make them profoundly influential in shaping galaxies and haloes.
Therefore, precisely extracting filaments from the underlying density field is a vital step for studying their characterizations and co-evolution with galaxies in vicinity to them. 

Galaxies, DM, and gas are all effective tracers of cosmic filaments. 
Galaxies are the most widely used tracer for identifying filaments because they are luminous and observable. However, as galaxies are sparse tracers of the underlying density field, the resulting filament network may differ from that traced by DM and gas. 
Cosmological simulations overcome this limitation by providing direct access to the DM and gas distributions, enabling a more complete characterization of filament properties \citep[e.g.][]{Kuchner+2020,Santoni+2024,Bahe+2025}.
DM dominates the gravitational potential of the cosmic web and governs the large-scale tidal field, whereas gas traces the baryonic component that fuels galaxy evolution.
Some studies compare the difference between filaments traced by galaxies and DM using cosmological simulations. 
\cite{Laigle+2018} performed a comparison between these filaments, finding that a small fraction of DM filaments lack any counterpart in the galaxy distribution.
In observations, shallow surveys are biased towards detecting more massive galaxies, which makes the identification of thicker filaments easier, particularly due to the influence of shot noise. 
The impact of different tracers on filament studies has yet to be systematically examined. 
Compared to DM, gas is an observable component that can be directly linked to future surveys. Using simulations from {\sc{The ThreeHundred}} project, \cite{Kuchner+2020} constructed filament networks from the gas density field surrounding galaxy clusters and assessed filament recovery using mock galaxy catalogues. They found that mass-weighted galaxy samples most accurately trace the gas-defined filaments. However, recovering thinner filamentary structures requires the inclusion of relatively lower-mass galaxies.

Motivated by the potential tracer dependence of filament identification, we use galaxies, gas, and DM as independent tracers to identify cosmic filaments in the TNG50-1 simulation. We systematically compare the properties of filaments traced by the three components, develop a matching scheme between different filament populations, and investigate how the inferred relations between galaxy properties and filament proximity depend on the adopted filament tracer.

This paper is structured as follows. In Sect.~\ref{sec:Data_and_filament_networks}, we describe the construction of filament catalogues with the \texttt{DisPerSE} algorithm based on the galaxy, DM, and gas tracers at $z=0$, as well as the methods used to evaluate filaments properties and establish the matching scheme.
In Sect.~\ref{sec:Filament_properties}, we systematically explore smoothing scales and calibrate cut thresholds to ensure robust filament identification. We analyze filament properties, including their lengths, widths, masses, and radial density profiles near nodes, saddles, and along the filaments.
In Sect.~\ref{sec:galaxy_properties}, we investigate galaxy properties as a function of the distance to the three types of filaments. 
In Sect.~\ref{sec:discussion}, we summarize our main findings on filament properties and galaxy properties--distance relation, discuss their robustness, possible physical origins, and present the main conclusions of this work.
In Appendix~\ref{appendix:pd}, we show the persistence diagrams used to assess the adopted cut thresholds for extracting DM and gas filaments.
In Appendix~\ref{appendix:Rf_bins}, we show the radial profiles of filaments grouped by their widths.
In Appendix~\ref{appendix:different_bins}, we show the effects of different radial binning schemes on the measured filament radial profiles. 
In Appendix~\ref{appendix:Rf_sigma_p}, we show radial profiles of different grid resolutions and smoothing scales, as well as the profiles measured in node regions, saddle regions, and in between, adopting a relatively high persistence threshold of $\sigma_{\rm p}=2.1$.
Finally, in Appendix~\ref{appendix:TNG100}, we compare the stellar mass--distance relations obtained from the TNG50-1 and TNG100-1 simulations.

\section{Data and filament networks}
\label{sec:Data_and_filament_networks}

\subsection{The TNG50-1 simulation}

Filaments used in this study are extracted from the TNG50-1 simulation, which is part of the IllustrisTNG simulation suite \citep{Pillepich+2018, Pillepich+2019, Nelson+2019}. 
The IllustrisTNG project, which uses the moving-mesh code \texttt{AREPO} \citep{Springel+2010}, is the next-generation successor to the magnetohydrodynamical cosmological simulation Illustris. 
The choice of TNG50-1 is motivated by its high spatial and mass resolution, which enables us to resolve the internal structure of filaments and investigate their gas density profiles over a wide range of scales. 
This is particularly important for our analysis, which focuses on resolving the radial profiles of gas filaments and characterizing properties of galaxies with stellar masses down to $10^{8}\,\mathrm{M}_{\odot}\,h^{-1}$.
TNG50-1, the highest-resolution run in the IllustrisTNG suite, evolves DM, gas, stars, black holes, and magnetic fields within a uniform periodic box of side length $35\,\mathrm{Mpc}\,h^{-1}$. It was initialized with $2160^{3}$ DM particles and $2160^{3}$ Voronoi gas cells. A small fraction of the gas cells are converted into stellar particles over time, while the total number of resolution elements remains roughly constant.
The mass resolution is $4.5 \times 10^{5}\,\mathrm{M}_{\odot}$ for DM particles and about $8.5 \times 10^{4}\,\mathrm{M}_{\odot}$ for baryons.
Gas cells are modeled using Voronoi cells, therefore they have adaptive volumes and densities, with masses that vary slightly around the target value. 
However, due to its modest simulation volume, TNG50-1 contains relatively few massive quenched galaxies.
We therefore complement our analysis with TNG100-1, whose larger volume provides a substantially larger sample of massive galaxies for investigating the dependence of galaxy properties on filament distance.
TNG50-1 and TNG100-1 adopts cosmological parameters given by \cite{Planck+2016}, that is, $\Omega_{\Lambda,0} = 0.6911$, $\Omega_{m,0} = 0.3089$, $\Omega_{b,0} = 0.0486$, $\sigma_{8} = 0.8159$, $n_{s} = 0.9667$, and $h = 0.6774$. 

\subsection{From tracers to filaments}
\label{sec:filament_extraction}

The first step is to construct the underlying density field for each tracer. This density field is then passed on to the publicly available algorithm Discrete Persistent Structure Extractor (\texttt{DisPerSE}; \citealp{Sousbie+2011}), which detects filaments based on the topology of the density field.
Given the different nature of the three tracers (gas, DM, and galaxies), the methodology to estimate the density field is different for each, which we detail next.

\subsubsection{Density field construction - DM}
\label{sec:reconstruction-DM}

We adopt the \texttt{CIC} (Cloud-in-Cell) scheme to distribute DM particles onto a regular mesh grid. We adopt two grid schemes: a relatively coarse grid with 256 cells per box side, corresponding to a cell size of $137\,\mathrm{kpc}\,h^{-1}$, and a finer grid with 512 cells per side, corresponding to a cell size of $68\,\mathrm{kpc}\,h^{-1}$. 
Next, we compute the normalized density field, defined as $\rho/\bar{\rho}$, where $\bar{\rho}$ denotes the cosmic mean density of DM. 
The resulting normalized density field is then smoothed to suppress small-scale features in the underlying density field. This smoothing is performed using a spherical Gaussian kernel of different sizes, as listed in Table~\ref{tab:grid_size_and_smoothing}.

\begin{table}
  \centering
  \color{black}
  \caption{Grid resolutions, smoothing scales, and other parameters adopted for filament extraction from DM, gas, subhalo, and galaxy tracers. 
For DM and gas, filaments are extracted from normalized density fields constructed on grids of different resolutions and smoothed with Gaussian kernels of varying widths (smoothing, in $\mathrm{kpc}\,h^{-1}$). 
For subhaloes, only a $512^3$ grid and a smoothing scale of $137\,\mathrm{kpc}\,h^{-1}$ are adopted, yielding a number of filaments comparable to those extracted from the DM and gas density fields with the same settings. 
Galaxy filaments are extracted directly from the discrete galaxy distribution. 
The columns list, from left to right, the tracer type, grid resolution, smoothing scale, cut threshold (\texttt{cut} value), the corresponding $\sigma_{\mathrm{p}}$, the \texttt{nsig} parameter used only for galaxy filament extraction, and the resulting number of filaments. $\sigma_{\mathrm{p}}$ is held fixed for different choices of grid size and smoothing for a given tracer.} 
  \label{tab:grid_size_and_smoothing}
  \begin{tabular}{lcccccccccr} 
    \hline
    Type & grid size & smoothing & \texttt{cut} & $\sigma_{\mathrm{p}}$ & \texttt{nsig} & $N_{\mathrm{f}}$  \\
    & & ($\mathrm{kpc}\,h^{-1}$)&&\\
    \hline
    gas  & $256^{3}$ & 137 & 5.45 & 0.6 & - & 2297\\
    \hline
    gas  & $512^{3}$ & 68  & 6.93 & 0.6 & - & 7325\\
         &           & 137 & 5.45 & 0.6 & - & 2577\\
         &           & 273 & 3.71 & 0.6 & - & 689 \\
         &           & 410 & 2.73 & 0.6 & - & 294\\
    \hline
    \hline
    DM   & $256^{3}$ & 137 & 10 & 0.7 & - & 2037\\
    \hline
    DM   & $512^{3}$ & 68  & 15.17 & 0.7 & - & 9129\\
         &           & 137 & 10 & 0.7 & - & 2561\\
         &           & 273 & 5.90 & 0.7 & - & 641\\
         &           & 410 & 4.09 & 0.7 & - & 284\\
    \hline
    \hline
    subhalo & $512^{3}$ & 137  & 15.8 & 0.3 & - & 2555 \\%& 23679 \\
    \hline
    \hline
    galaxy         & Delaunay  & -  & - & - & 4 & 218 \\%& 23679 \\
    \hline

  \end{tabular}
\end{table}

\subsubsection{Density field construction - gas}
\label{sec:reconstruction-gas}

\begin{figure}
	\includegraphics[width=\columnwidth]{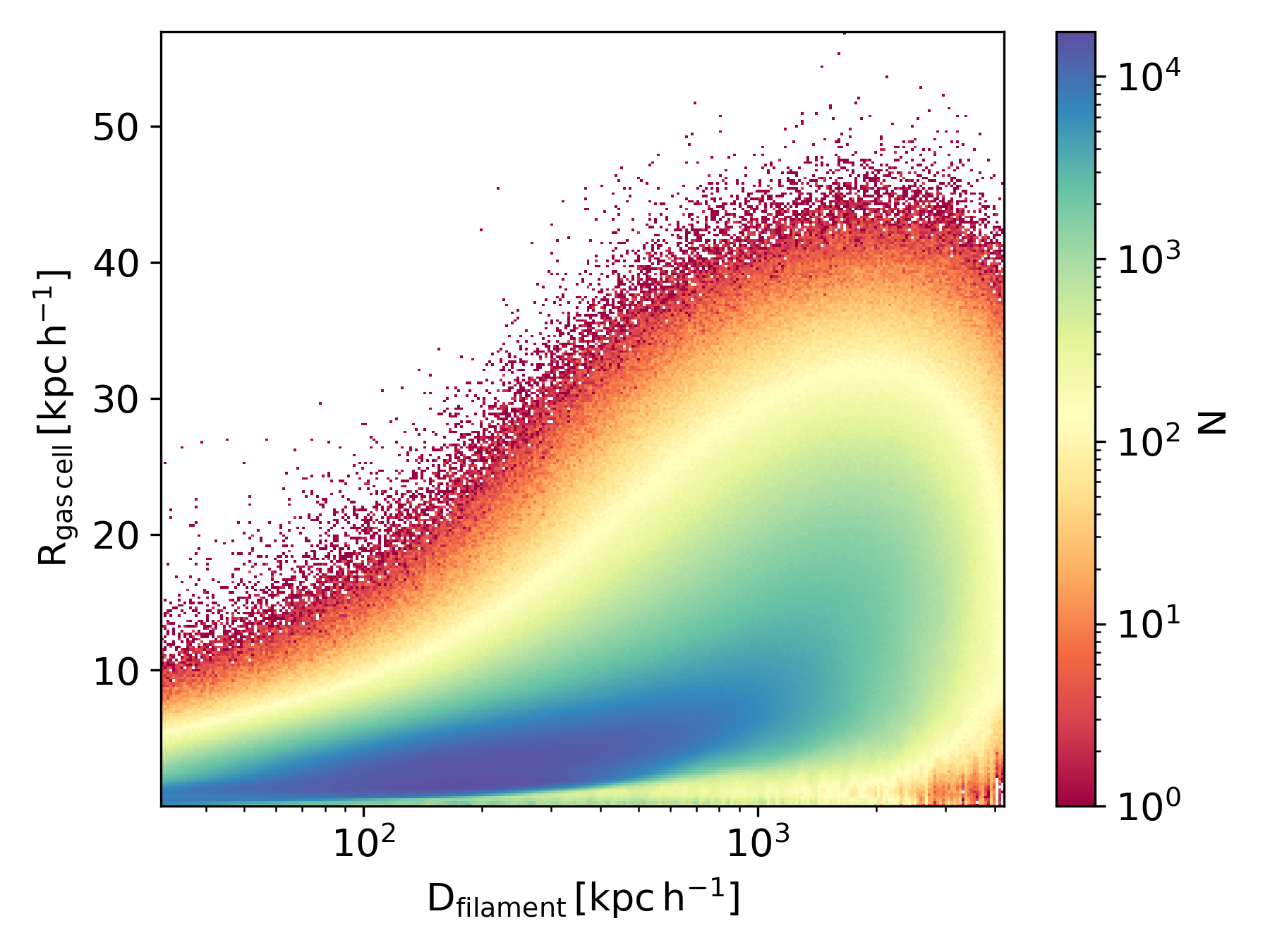}
    \caption{Gas Voronoi cell radius as a function of distance to the nearest filament.
     Most gas cells are concentrated near filaments, and their sizes decrease with decreasing distance to the nearest filament.} 
    \label{fig:gas_cell_radius}
\end{figure}

Unlike DM particles, gas in TNG50-1 is modeled using Voronoi cells with sizes ranging from $10^{-2}$ to $10^{2}\,\mathrm{kpc}\,h^{-1}$. As shown in Fig.~\ref{fig:gas_cell_radius}, the size of each gas cell is adaptive and depends on the local environment, manifested by the fact that gas in dense regions has high spatial resolution, while gas cells in low-density regions have comparatively larger sizes. 
It is more appropriate to associate gas cells with a regular mesh grid, which we can later smooth on a range of scales. Moving from a Voronoi to a regular mesh grid can be achieved by using the \texttt{Voxelize}\footnote{\url{https://github.com/leanderthiele/voxelize}} algorithm. \texttt{Voxelize} maps gas Voronoi cells, each with an associated volume and density, onto a cubic lattice of voxels using a spherical top-hat kernel, where the radius of kernel can be specified individually for each particle. This procedure constructs a continuous 3D gas density field suitable for filament extraction.

Gas density fields are also constructed with two grid resolutions: a coarse grid of $256^{3}$, and a finer grid of $512^{3}$, corresponding to cell sizes of approximately 137 and $68\,\mathrm{kpc}\,h^{-1}$, respectively. These cell sizes are much larger than the radius of gas Voronoi cells in the vicinity of filaments as shown in Fig.~\ref{fig:gas_cell_radius}. 
This is expected, since higher densities are associated with smaller Voronoi cell sizes.
Similar to the DM field, the gas density field is normalized by the cosmic mean gas density and subsequently smoothed with Gaussian kernels across the range of scales listed in Table~\ref{tab:grid_size_and_smoothing}.

\subsubsection{Density field construction - galaxies}
\label{sec:reconstruction-gals}

In the TNG50-1 simulation at $z=0$, there are only 7560 galaxies with $M_* > 10^8\,\mathrm{M}_\odot\,h^{-1}$, which corresponds to a mean inter-galaxy separation of $1.8\,\mathrm{Mpc}\,h^{-1}$. 
Such sparse sampling is insufficient to construct a finely resolved density field. Instead, 
we extract galaxy filaments from the discrete galaxy distribution using the Delaunay tessellation, which reconstructs a continuous, adaptive density field by interpolating densities within tetrahedra defined by neighbouring galaxies. This approach naturally traces density variations in sparsely sampled regions, making it well suited for galaxy data.

\subsubsection{Density field construction - subhaloes}
\label{sec:reconstruction-subhalos}
We will also consider subhalos as a tracer that bridges the DM/gas and galaxy distributions. We select subhaloes with a total mass greater than $10^{8}\,\mathrm{M}_{\odot}\,h^{-1}$, resulting in a sample of 623,709 subhalos. This selection provides a sufficiently dense tracer population to generate a smooth density field with the same grid resolution and smoothing scale as adopted for the DM and gas fields. 

\subsubsection{Filament extraction}

Filaments are identified using the \texttt{DisPerSE} algorithm, which extracts the filamentary skeleton of a density field based on discrete Morse theory and persistence homology. The \texttt{DisPerSE} identifies the topology of the density field by locating its critical points and connecting them through integral lines of gradient flow.
Critical points correspond to locations where the gradient of the density field vanishes, including maxima, minima, and saddle points. Maxima correspond to density peaks typically associated with galaxy clusters or haloes, minima trace the location of voids, saddle points mark the transition regions between neighbouring overdensities.
Arcs are integral lines that connect saddle points to maxima along the gradient of the density field. 
In this work, a filament is defined as two nodes connected via a saddle point (i.e., composed of two arcs meeting at the saddle).

To eliminate spurious structures introduced by noise and sampling fluctuations, \texttt{DisPerSE} adopts persistent homology to quantify the significance of each topological feature. 
The persistence of a pair of critical points measures the density contrast between them and provides a natural way to remove structures below a chosen significance threshold.
Galaxy distributions are sparse and discrete, making a significance threshold based on Poisson statistics more appropriate. In contrast, DM and gas density fields are continuous fields defined on a grid, for which a density-based persistence \texttt{cut} provides a more direct control of the extracted filament structures.

For discrete point distributions, such as galaxies, the cut threshold is commonly expressed in units of statistical significance, denoted by  \texttt{nsig}. 
This threshold quantifies how unlikely a given topological feature is to arise from Poisson noise in the discrete sampling of the density field. 
In this work, we adopt a persistence threshold of $\texttt{nsig}=4$ when extracting filaments from discrete galaxy distribution.

For density fields defined on regular grids, including subhalo, DM and gas density fields, we express the cut threshold as a dimensionless quantity, 
$\sigma_{\rm p}=\texttt{cut}/\sigma$, where \texttt{cut} is the cut threshold used in \texttt{DisPerSE} and $\sigma$ is the standard deviation of the smoothed, normalized density field. 
This is because the intrinsic fluctuation amplitudes of DM/gas/subhalo density fields differ, and therefore the same absolute cut thresholds does not correspond to the same relative significance in these different fields. However, the normalization places the cut thresholds of different density fields on a common scale, facilitating comparisons between different tracers. 
This definition of $\sigma_{\rm p}$ is introduced solely for filaments extracted from density fields and should not be confused with the \texttt{nsig} parameter used by \texttt{DisPerSE} when extracting filaments directly from discrete galaxy catalogues. For example, in 
Table~\ref{tab:dm_gas_all_cuts}, the columns $\text{cut}_{\mathrm{DM}}$ and $\text{cut}_{\mathrm{gas}}$ list the cut thresholds adopted for extracting DM and gas filaments, while $\sigma_{\mathrm{p,DM}}$ and $\sigma_{\mathrm{p,gas}}$ report these values in units of $\sigma$.
To further assess the suitability of the adopted $\sigma_p$ thresholds, we examine the corresponding persistence diagrams, which are presented in Appendix~\ref{appendix:pd} (Fig.~\ref{fig:pd_appendix}). These diagrams illustrate the distribution of persistence pairs and show that the adopted thresholds select structures with relatively high persistence, thereby helping to exclude low-persistence features that may be associated with noise.

\subsection{Filament characterizations}

The structural properties of filaments are typically characterized by their radial density profiles, widths, and lengths. 
These properties exhibit substantial diversity across the filament population. 
For instance, \cite{Bahe+2025} showed that filament widths, lengths, and densities span more than two orders of magnitude in the TNG100-1 and EAGLE simulations, highlighting the heterogeneous nature of the cosmic web. 
In addition, \cite{Espinosa+2024} found that short and long filaments exhibit systematically different structural properties and evolutionary paths. 
Motivated by these studies, we compare the radial profiles, widths, and lengths of filaments traced by galaxies, DM, and gas to investigate how the inferred filament properties depend on the adopted tracer.

\subsubsection{Filament radial profiles}\label{sec:radial_profiles}

\begin{table}
  \centering
  \caption{DM and gas filaments are extracted from their respective $512^{3}$ normalized density fields, smoothed with a Gaussian kernel of radius $137\,\mathrm{kpc}\,h^{-1}$. 
  Filaments are identified using a range of \texttt{cut} values, as listed in the table.
  The first and second columns show the number of DM filaments ($N_{\mathrm{f,DM}}$) and gas filaments ($N_{\mathrm{f,gas}}$), respectively. 
  The third and fourth columns list the \texttt{cut} values applied to the DM and gas density fields ($\text{cut}_{\mathbf{DM}}$ and $\text{cut}_{\mathrm{gas}}$). 
  The last two columns give the corresponding thresholds expressed in units of the standard deviation of the smoothed fluctuation fields, $\sigma_{\mathrm{p,DM}}$ and $\sigma_{\mathrm{p,gas}}$.
  For the threshold values in the first row ($\text{cut}_{\mathrm{DM}}=190$, $\text{cut}_{\mathrm{gas}}=90$), the numbers of extracted DM and gas filaments are comparable
  to those identified directly from the discrete galaxy distribution via Delaunay tessellation using a $4\sigma$ persistence threshold, yielding 218 filaments.
  For the lowest threshold in the last row ($\text{cut}_{\mathrm{DM}} = \rho_{\mathrm{cut}}/\bar{\rho} = 4.3$), all grid cells with DM masses exceeding $10^8\,\mathrm{M}_\odot\,h^{-1}$ are selected.
  The bolded 4th and 8th rows are used for matching with galaxy and subhalo filaments, respectively.
  }
  \label{tab:dm_gas_all_cuts}
  \begin{tabular}{lcccccccccr} 
    \hline
    $N_{\mathrm{f,DM}}$ & $N_{\mathrm{f,gas}}$ & $\text{cut}_{\mathrm{DM}}$ & $\text{cut}_{\mathrm{gas}}$ & $\sigma_{\mathrm{p,DM}}$ & $\sigma_{\mathrm{p,gas}}$ \\
    \hline
    213 & 214 & 190 & 90 & 13.0 & 9.6 \\
    387 & 361 & 100 & 60 & 6.9 & 6.4 \\
    533 & 570 & 70 & 40 &4.8 & 4.3 \\
    \textbf{747} & \textbf{755} & \textbf{47} & \textbf{30} &\textbf{3.2} & \textbf{3.2} \\
    873 & 903 & 40 & 25 &2.7 & 2.7 \\
    1115 & 1090 & 30 & 20 &2.1 & 2.1 \\
    1558 & 1792 & 20 & 10 &1.4 & 1.1 \\
    \textbf{2561} & \textbf{2577} & \textbf{10} & \textbf{5.45} &\textbf{0.7} & \textbf{0.6} \\
    4381 & 4076 & 4.3 & 2.5 &0.3 & 0.3\\
    \hline
  \end{tabular}
\end{table}

In the DisPerSE output, each filament spine is represented by a sequence of connected straight-line segments.
To obtain the radial density profiles around DM (gas) filaments, we first compute those of individual DM (gas) segments.
For each segment, particles within a cylindrical volume along the filament axis are selected, and their radial distance from the spine is measured. 
The particles are then grouped into 14 logarithmic bins ranging from $25\,\mathrm{kpc}\,h^{-1}$ to $5\,\mathrm{Mpc}\,h^{-1}$. 
Logarithmic binning provides higher radial resolution in the inner regions while maintaining a sufficient number of particles at large radii.
The total mass within each bin is summed and then normalized by the corresponding cylindrical shell volume to obtain the local density. 
The radial density profiles of all segments are then averaged to produce the overall radial density profile, with the standard error of the mean used to quantify the associated uncertainty. 
To improve computational efficiency, radial profiles are computed using a downsampled subset (1/100) of DM and gas particles.

\subsubsection{Filament width and length}
\label{sec:filament_width}

To accurately determine the filament width $R_{\mathrm{f}}$, we adopt the method described in \cite{Bahe+2025}. 
% To accurately obtain the filament width, 
We choose a finer radial binning than that used for the radial density profiles.
For each DM, gas, subhalo, and galaxy filament, we measure the radial density profile around its spine using the corresponding DM, gas, subhalo, and subhalo distributions, respectively. The subhalo distribution is used for galaxy filaments to provide sufficient sampling of the radial density profile.
For a given filament, we consider its all segments and compute the DM density within concentric cylindrical shells of width $25\,\mathrm{kpc}\,h^{-1}$, extending radially out to $5\,\mathrm{Mpc}\,h^{-1}$ from the filament spine. 
For each radial bin, we sum the masses of all particles from all segments of the filament and divide this total mass by the corresponding total cylindrical-shell volume. 
The resulting density profile therefore represents the radial density distribution of the entire filament.
To estimate the local background density $\rho_{\rm{floor}}$, we compute the minimum of the mean density evaluated within a sliding radial window of width $1\,\mathrm{Mpc}\,h^{-1}$ along the filament profile. 
The filament width is then defined as the smallest radius at which the density profile decreases to within a factor two of $\rho_{\rm{floor}}$. For the filament width measurement, we use a downsampled subset (1/100) of the DM and gas particles.
As shown in Fig.~\ref{fig:Rf_bins}, there exists a clear correspondence between the measured filament width and radial profile.

The filament length is computed as the sum of the lengths of all segments that constitute the filament spine.

\subsection{Matching filaments}

Given how each filament network is constructed, finding a combination of grid size, smoothing length, and persistence in each tracer that yields similar filaments is not straightforward.
We therefore develop a filament matching technique that allows us to more systematically study the equivalence of different filamentary networks, as revealed by different tracers. We present two matching schemes, one that matches filaments traced by galaxies or subhalos and DM (a two-way match), and an extension that allows us to match filaments traced by galaxies or subhalos, DM, and gas (a three-way match).

\subsubsection{Two-way filament match}
\label{sec:two-way-match}

We perform a matching between galaxy and DM filaments based on both nodes and filament-type saddle points. For each galaxy filament $i$, we denote its two endpoint nodes as $N_{1,i}$ and $N_{2,i}$, and its saddle point as $S_{i}$. 
Similarly, for each DM filaments, the nodes are denoted as $N^{\rm DM}_{1,j}$ and $N^{\rm DM}_{2,j}$, and the saddle as $S^{\rm DM}_{j}$.
We define the matching radius as $aR_{\mathrm{f}}$, where $R_{\mathrm{f}}$ is the filament width (computed as described in Sect.~\ref{sec:filament_width}) and $a=1, 2,$ or $3$. 
Since filament width varies substantially from thin filaments to thick filaments, the effective matching radius can range from a tens of kpc to several Mpc.
For a given galaxy filament $i$, we identify all DM saddle points $S^{\rm DM}_{j}$ located within its matching radius, satisfying 
\begin{equation}
D(S_{i},S^{\rm DM}_{j})=|S_{i}-S^{\rm DM}_{j}|<a\,R_{\mathrm{f}}.
\end{equation}

Noting that multiple DM saddle candidates may exist, we then check whether the nodes can be matched. We define the pairwise distances: $D(N_{1,i},N^{\rm DM}_{1,j})$, $D(N_{2,i},N^{\rm DM}_{2,j})$, $D(N_{1,i},N^{\rm DM}_{2,j})$, and $D(N_{2,i},N^{\rm DM}_{1,j})$.
The DM filament $j$ is considered as a matched counterpart of galaxy filament $i$ if either of the following conditions holds:
\begin{equation}
\begin{aligned}
D(N_{1,i},N^{\rm DM}_{1,j})<a\,R_{\mathrm{f}} \,\,\text{and}\,\, D(N_{2,i},N^{\rm DM}_{2,j})<a\,R_{\mathrm{f}},\,\text{or}\\
D(N_{1,i},N^{\rm DM}_{2,j})<a\,R_{\mathrm{f}} \,\,\text{and}\,\, D(N_{2,i},N^{\rm DM}_{1,j})<a\,R_{\mathrm{f}}.
\end{aligned}
\end{equation}

\subsubsection{Three-way filament match}
\label{sec:three-way-match}

%%%%
The saddle points of subhalo, DM, and gas filaments are denoted by $S_{i}$, $S^{\rm DM}_{j}$, and $S^{\rm gas}_{k}$, respectively.

For a given subhalo filament $i$, we identify all DM saddle points $S^{\rm DM}_{j}$ and gas saddle points $S^{\rm gas}_{k}$ located within the matching radius $aR_{\mathrm{f}}$ of $S_{i}$. In addition, the separation between $S^{\rm DM}_{j}$ and $S^{\rm gas}_{k}$ is also required to be smaller than $aR_{\mathrm{f}}$. These conditions are expressed as:
\begin{equation}
\begin{aligned}
&D(S_{i},S^{\rm DM}_{j})<a\,R_{\mathrm{f}},\\
&D(S_{i},S^{\rm gas}_{k})<a\,R_{\mathrm{f}},\\
&D(S^{\rm DM}_{j},S^{\rm gas}_{k})<a\,R_{\mathrm{f}}.
\end{aligned}
\end{equation}

For filaments that satisfy the saddle point matching criteria above, we further examine whether their nodes can also be matched. 
Each filament has two nodes, denoted by $N_{i}=(N_{1,i},N_{2,i})$, $N^{\rm DM}_{j}=(N^{\rm DM}_{1,j},N^{\rm DM}_{2,j})$, $N^{\rm gas}_{k}=(N^{\rm gas}_{1,k},N^{\rm gas}_{2,k})$, for subhalo, DM, and gas filaments, respectively.

For the first node of subhalo filament, $N_{1,i}$, we search for a pair of nodes $N^{\rm DM}_{\pi,j}$ and $N^{\rm gas}_{\lambda,k}$, with $\pi,\lambda\in\{1,2\}$, such that both nodes lie within a distance $aR_{\mathrm{f}}$ of $N_{1,i}$, and their mutual separation is also smaller than $aR_{\mathrm{f}}$.
\begin{equation}
\begin{aligned}
&D(N_{1,i},N^{\rm DM}_{\pi,j}) <aR_{\mathrm{f}},\\
&D(N_{1,i},N^{\rm gas}_{\lambda,j})<aR_{\mathrm{f}},\\
&D(N^{\rm DM}_{\pi,j},N^{\rm gas}_{\lambda,j}) <aR_{\mathrm{f}}.
\end{aligned}
\end{equation}

If such a pair exists, we then examine the second galaxy node $N_{2,i}$. Specifically, we require that the remaining DM node $N^{\rm DM}_{\pi^{'},j}$ and $N^{\rm gas}_{\lambda^{'},k}$ (with $\pi^{'}\neq\pi$ and $\lambda^{'}\neq\lambda$) are both located within a distance $aR_{\mathrm{f}}$ of $N_{2}$, and that their mutual separation is also smaller than $aR_{\mathrm{f}}$.
\begin{equation}
\begin{aligned}
&D(N_{2,i},N^{\rm DM}_{\pi^{'},j})<aR_{\mathrm{f}},\\
&D(N_{2,i},N^{\rm gas}_{\lambda^{'},j})<aR_{\mathrm{f}},\\
&D(N^{\rm DM}_{\pi^{'},j},N^{\rm gas}_{\lambda^{'},j})<aR_{\mathrm{f}}.
\end{aligned}
\end{equation}

A match among the three tracers is established only if both saddles and node pairs meet these criteria.

\begin{figure*}
    \centering
    \includegraphics[width=\textwidth]{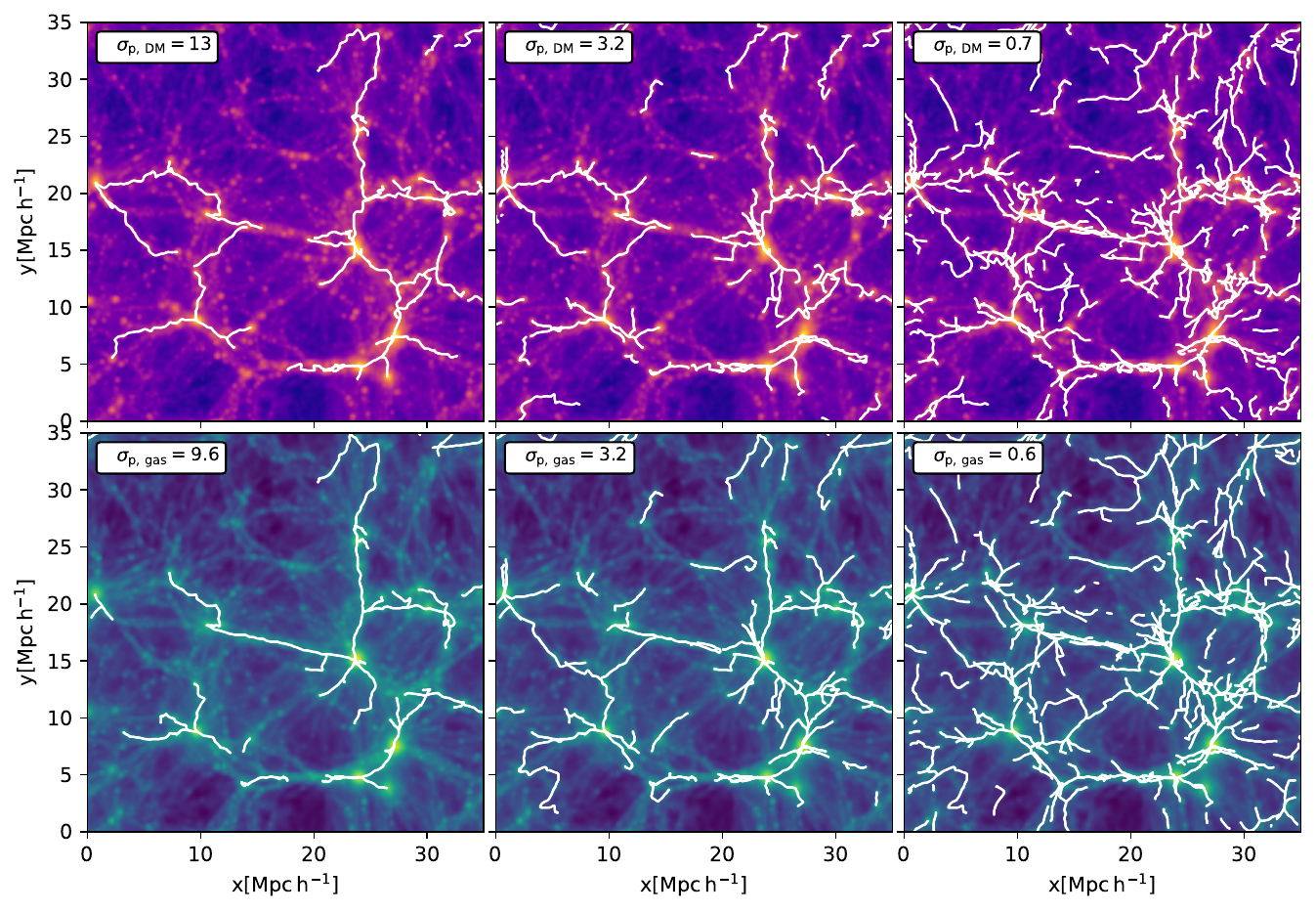}
    \caption{DM and gas filaments overlaid on their respective normalized density fields under different cut thresholds.
    The top row shows the DM filaments overlaid on the projected DM normalized density field, while the bottom row shows the gas filaments overlaid on the projected gas normalized density field, both extracted from the same spatial slice with thickness $\sim 7\, \mathrm{Mpc}\,h^{-1}$. From left to right, the cut threshold used for filament identification is decreased, resulting in an increasing number of detected filaments.
    In each panel, white lines of densely distributed points connected into lines represent the identified filaments, with the white points marking the midpoints of individual segments assembled into continuous filaments. Gas filaments are generally smoother than DM filaments, and smaller $\sigma_{\rm p}$ values lead to the detection of more filaments.} 
    
    \label{fig:filaments_on_field_three}
\end{figure*}

\section{Filament properties}
\label{sec:Filament_properties}

In this section, we analyze the properties of gas, DM, and subhalo filaments. We focus on the radial density profiles of the well-sampled gas and DM filaments, while also comparing the lengths and widths across all three tracers.

Filament networks have a strong dependence not only on the tracer but also, for a given tracer, on the chosen values for persistence, grid size, and smoothing scale. For example, for a given grid resolution or smoothing scale, the cut threshold determines the ``strength'' of filaments within the network. As the cut threshold increases, progressively less significant topological features are eliminated, resulting in a filament network that highlights only the most prominent structures. Consequently, the total number of identified filaments decreases as only those associated with high signal-to-noise topological features are retained. Similarly, for a given persistence, changes in the grid or smoothing size dictate the scales below which filaments cannot be detected. All of these choices mean that it can be difficult to directly compare filaments reconstructions. Therefore, in this section, we characterize filament networks using a variety of choices of persistence, grid size, and smoothing, as per Tables~\ref{tab:grid_size_and_smoothing} and~\ref{tab:dm_gas_all_cuts}. 

Note that having the same grid size and smoothing length applied to gas, DM or subhalo normalized density fields does {\em not} mean that they have the same effective smoothing because DM and gas particles are modeled with different intrinsic resolutions. The advantage of having common cell sizes and smoothing scales is that we can study the impact of each in a systematic way in each tracer, but comparisons across tracers are more complicated. 
Another important subtlety is that smoothing scale and grid size do not commute when approaching the grid's Nyquist frequency, which is the highest spatical frequency that can be reliably sampled by the grid, because of aliasing.
Therefore, we choose to look at these two effects separately.

We have chosen to explore the impact of smoothing and grid size on the radial profiles of gas and DM filaments using fixed $\sigma_{\rm p}$ values ($0.6$ for gas and $0.7$ for DM, as per Table~\ref{tab:grid_size_and_smoothing}) and then explore nine pairs of cut thresholds at a fixed grid size and smoothing scale (see Table~\ref{tab:dm_gas_all_cuts}). The threshold pair values listed in Table~\ref{tab:dm_gas_all_cuts} are chosen because they result in nearly equivalent numbers of DM and gas filaments and have a very similar value of $\sigma_{\rm p}$
(although they correspond to a different \texttt{cut} value in the gas or DM density fields). Galaxies are too sparse to allow robust profile measurements, and they are not considered in this section (but are considered in Sect.~\ref{sec:galaxy_properties}). Instead, we construct a normalized density field of subhalos as detailed in Sect.~\ref{sec:reconstruction-subhalos}, as a transition tracer between DM particles and galaxies that is sufficiently dense to be compared with gas and DM filaments.

In Sections \ref{sec:fil_persistence} and \ref{sec:fil_grid_and_smoothing} we focus explicitly on cut threshold, grid cell size, and smoothing and their impact on the radial profiles of gas and DM filaments. Based on this analysis, we then choose a combination of persistence, grid cell size and smoothing length to investigate radial profiles {\em along} filaments in Sect.~\ref{sec:fil_profile_regions}. Sect.~\ref{sec:fil_length_and_width} compares the length and width of gas, DM, and subhalo filaments and, finally, Sect.~\ref{sec:prop_matched_unmatched} compares the radial profiles, length and width of matched and unmatched filaments in DM, gas, and subhalo filaments.

\subsection{The impact of cut thresholds}
\label{sec:fil_persistence}

Fig.~\ref{fig:filaments_on_field_three} shows the impact of cut threshold on the reconstruction of gas and DM filaments. It shows the underlying density fields for DM and gas, constructed on a $512^3$ grid as detailed in sections~\ref{sec:reconstruction-DM} and~\ref{sec:reconstruction-gas}, respectively. The fields are smoothed with a Gaussian kernel of scale $137\,\mathrm{kpc}\,h^{-1}$
to suppress small-scale noise. We show the case of three cut threshold pairs, with $\sigma_{\mathrm{p,DM}}$ of 13, 3.2, and 0.7, as well as $\sigma_{\mathrm{p,gas}}$ of 9.6, 3.2, and 0.6. These cut threshold pairs are chosen because they result in nearly equivalent numbers of DM and gas filaments. As $\sigma_{\rm p}$ increase, the number of filaments decreases, leaving only the more prominent ones.

While the total number of DM and gas filaments is nearly identical for each pair of cut thresholds (top vs. bottom panels of Fig.~\ref{fig:filaments_on_field_three}), their spatial distributions and physical extents do not strictly overlap.
This reflects the underlying density fields, which show qualitative differences in their visual appearance: while the DM field exhibits numerous distinct peaks, the gas field appears smoother and more continuous, with the corresponding filaments also showing a smoother appearance. 
These differences are quantified through the filament radial profiles discussed below.
Certain filaments appear only in the gas filament network but are absent in the DM network, and vice versa. 
The subsequent analysis shows that the gas distribution within the filaments is indeed smoother than the DM distribution \citep[see also e.g.][]{Bahe+2025}. 

\begin{figure*}
    \centering
    \color{black}
    \includegraphics[width=\textwidth]{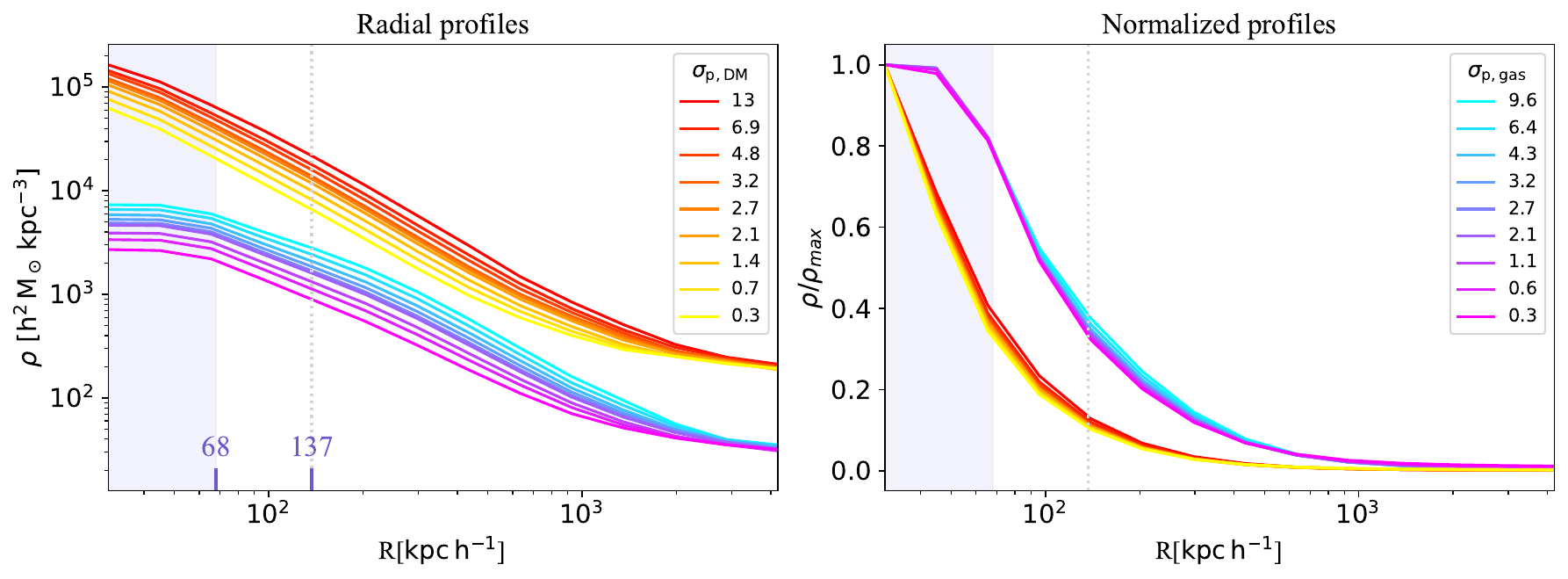}
    \caption{Radial density profiles of DM and gas filaments extracted with different cut thresholds. 
    The analysis is performed on a $512^{3}$ grid, smoothed with a Gaussian kernel of $137\,\mathrm{kpc}\,h^{-1}$.
    Radial profiles measured around filament spines are shown using color-coded curves: the red-to-orange colormap corresponds to DM profiles, while the blue-to-magenta colormap corresponds to gas profiles, with different colors indicating different cut thresholds.
    The left panel shows the absolute radial density profiles, and the right panel shows the corresponding normalized profiles. The shaded region marks the scale of $68\,\mathrm{kpc}\,h^{-1}$, corresponding to the grid cell size applied when constructing the underlying normalized density field. The vertical dotted grey line denotes $137\,\mathrm{kpc}\,h^{-1}$, indicating the smoothing scale.
    As $\sigma_{\rm p}$ decreases, filaments become less dense and less extended. In addition, gas filaments are systematically less dense and more extended than DM filaments.}
    \label{fig:profiles_all_cuts}
\end{figure*}

\begin{figure*}
    \centering
    \color{black}
    \includegraphics[width=\textwidth]{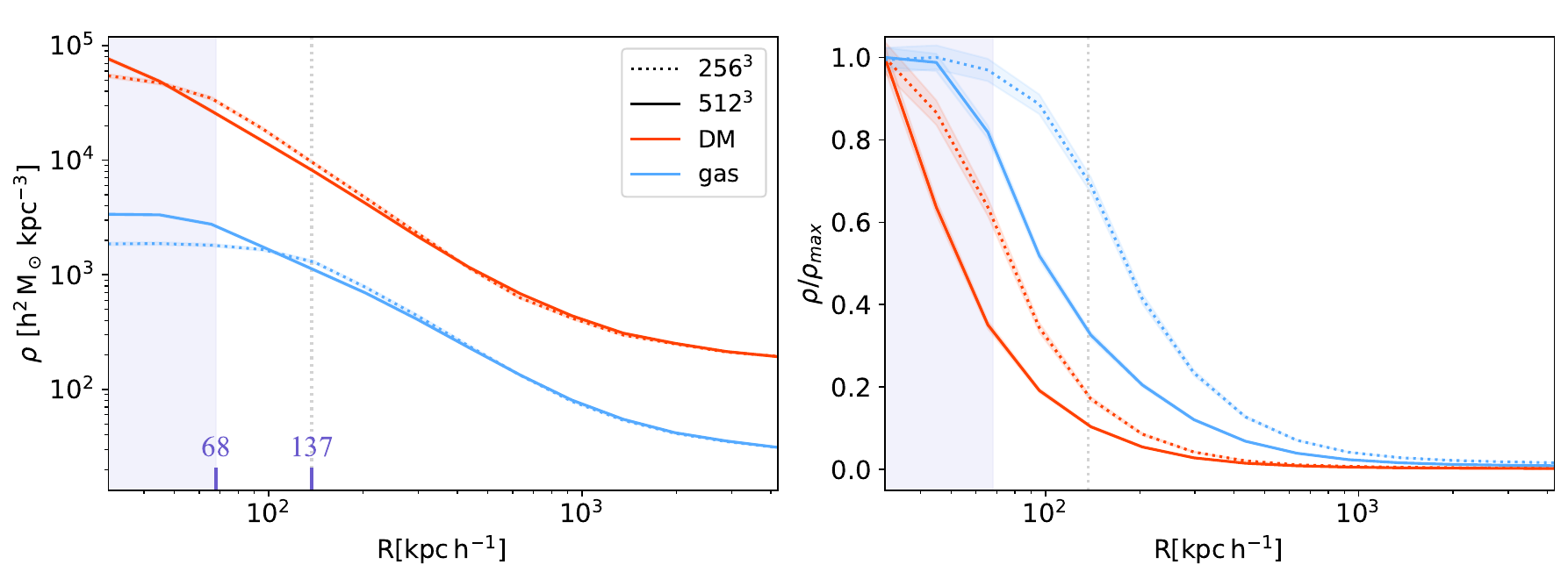}
    \caption{Radial density profiles of DM and gas filaments extracted from density fields constructed on $256^{3}$ (dotted lines) and $512^{3}$ (solid lines) grids. The density fields are smoothed with a Gaussian kernel of $137\,\mathrm{kpc}\,h^{-1}$. The values of $\sigma_{\rm p}$ are 0.7 for DM and 0.6 for gas.
    The shaded regions indicate the standard error of the mean (SEM) of the radial profiles.}
    Filaments identified on $256^{3}$ grids exhibit more extended profiles than those on $512^{3}$ grids, indicating a non-negligible impact of grid resolution on the inferred radial filament structure.
    \label{fig:profiles_all_grids}
\end{figure*}

\begin{figure*}
    \color{black}
    \centering
    \includegraphics[width=\textwidth]{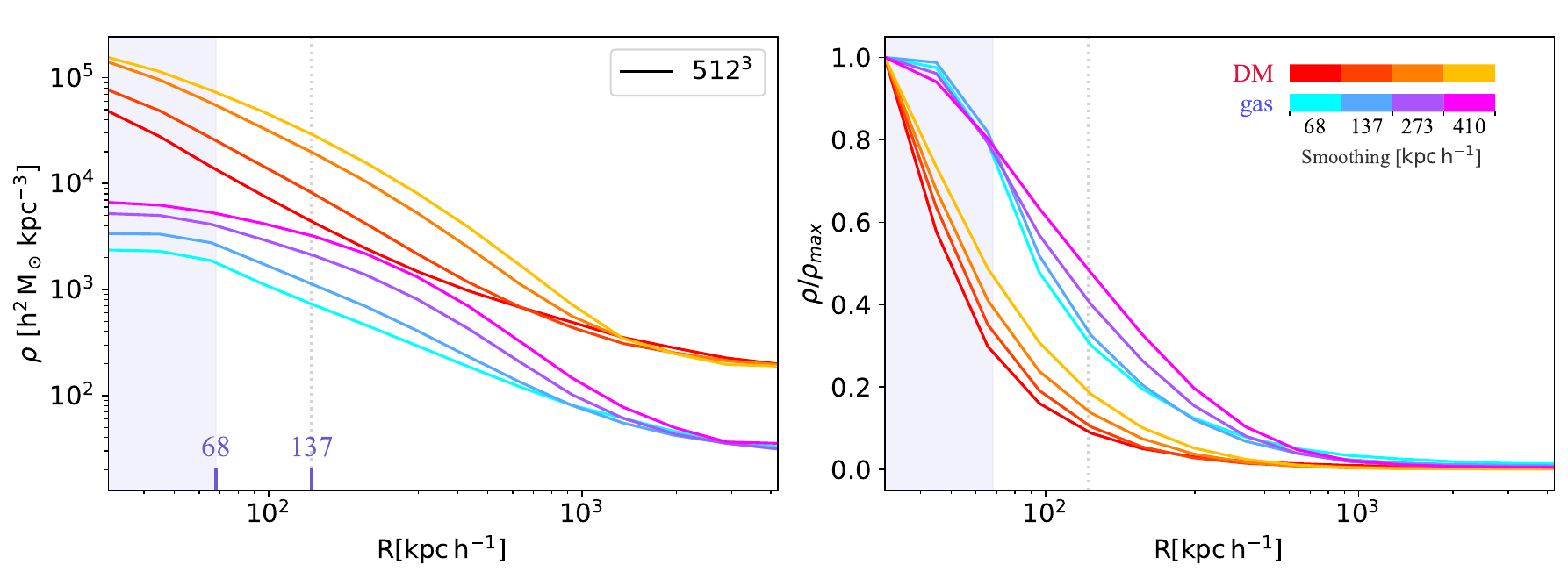}
    \caption{Radial density profiles of DM and gas filaments extracted from density fields constructed on $512^{3}$ grids. The density fields are smoothed with a Gaussian kernel of 68, 137, 273, $410\,\mathrm{kpc}\,h^{-1}$. The values of $\sigma_{\rm p}$ are 0.7 for DM and 0.6 for gas. Increasing the smoothing scale yields denser and more extended filaments.}
    \label{fig:profiles_all_smooth}
\end{figure*}

\begin{figure*}
    \centering
    \color{black}
    \includegraphics[width=\textwidth]{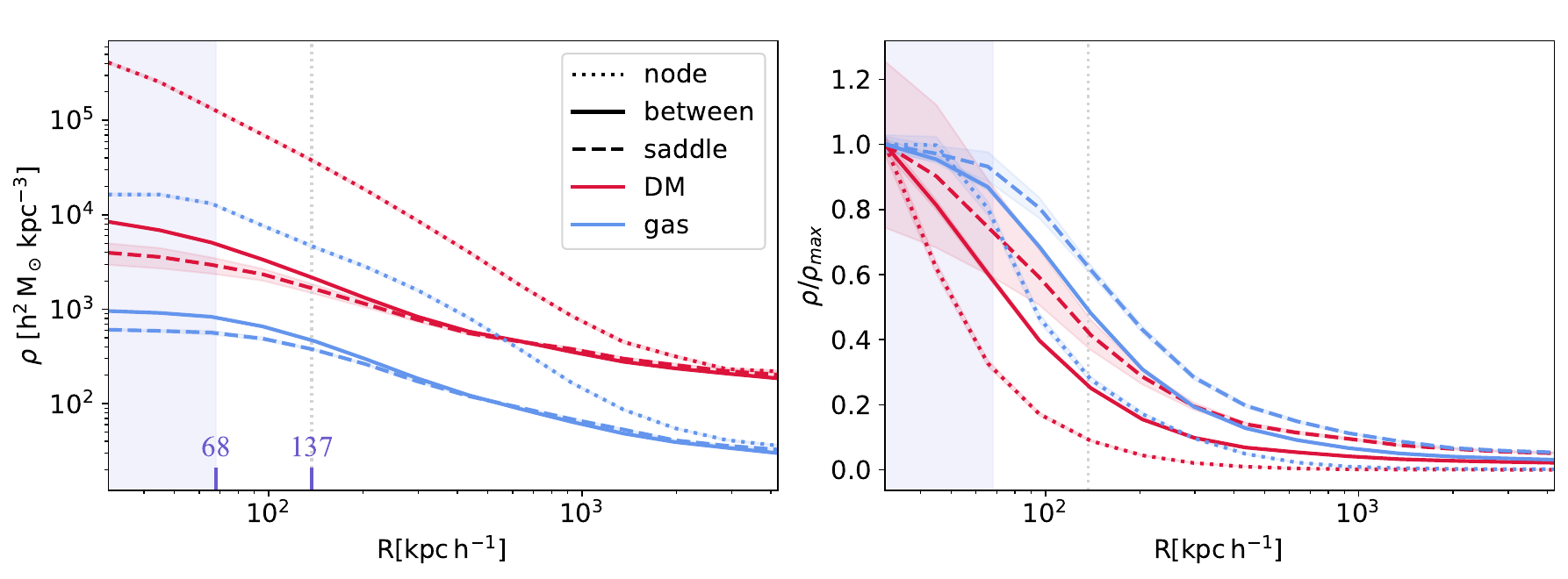}
    \caption{Radial profiles of filaments near nodes, saddles, and in between regions. The values of $\sigma_{\rm p}$ are 0.7 for DM and 0.6 for gas.The left panel shows the radial density profiles, and the right panel shows the normalized profiles. Red color represents DM, and blue color represents gas. Dotted lines correspond to the node regions, dashed lines to the saddle regions, and solid lines to the between regions. The shaded regions indicate the standard error of the mean (SEM) of the radial profiles.
    The three regions exhibit distinct radial profiles: node regions are the densest and most cuspy, while saddle regions are the least dense and most extended.}
    \label{fig:nsb_profile}
\end{figure*}

To compare the properties of these filament networks in more detail, we computed their radial profiles using DM (gas) particles around DM (gas) filaments according the methodology in section \ref{sec:radial_profiles}. 
Fig.~\ref{fig:profiles_all_cuts} shows the radial profiles of DM and gas filaments extracted using nine sets of cut thresholds listed in Table~\ref{tab:dm_gas_all_cuts}. 
The left panel shows the density profiles, and the right panel shows the profiles normalized to their maximum values. 
DM filaments are denser than gas filaments, with central densities differing by up to an order of magnitude. 
As the $\sigma_{\rm p}$ values decrease, the extracted filaments become progressively less dense, showing that the filaments identified at higher cut thresholds are more prominent. 
The right panel shows that gas filaments are systematically more extended than DM filaments at all cut thresholds, and lower $\sigma_{\rm p}$ values correspond to less extended filament profiles. 
We note that the central cusps seen in DM profiles, unlike the smooth cores in gas profiles, are numerical artifacts caused by the binning scheme. Finer radial binning in the central region yields cored profiles, as shown in Fig.~\ref{fig:profiles_all_cuts_appendix} of Appendix~\ref{appendix:different_bins}. However, we note that this central feature lies below our grid cell size of $68\,\mathrm{kpc}\,h^{-1}$ and we are therefore limited in how well we can characterise the very central regions of filament profiles.

\subsection{The impact of grid and smoothing}
\label{sec:fil_grid_and_smoothing}

To investigate the impact of grid resolution and smoothing scale on the radial profiles of filaments, we consider grid resolutions of $512^{3}$ and $256^{3}$. For the $512^{3}$ grid, four Gaussian smoothing scales of 68, 137, 273, and $410\,\mathrm{kpc}\,h^{-1}$ are applied. For the $256^{3}$ grid, only smoothing scale of $137\,\mathrm{kpc}\,h^{-1}$ is adopted for comparison. In this subsection, we adopt fixed cut thresholds of $\sigma_{\rm p}=0.7$ for DM filaments and $\sigma_{\rm p}=0.6$ for gas filaments. The corresponding \texttt{cut} values and numbers of filaments are listed in Table~\ref{tab:grid_size_and_smoothing}.

Fig.~\ref{fig:profiles_all_grids} presents radial profiles for DM and gas filaments extracted at two grid resolutions, $256^{3}$ and $512^{3}$ using a Gaussian smoothing scale of $137\,\mathrm{kpc}\,h^{-1}$. 
The left panel reveals that filaments extracted from the $512^{3}$ grid are systematically denser near their centers compared to those derived from the $256^{3}$ grid. At larger radii, extending to several hundred kiloparsecs, the profiles from the two resolutions converge.
The normalized profiles (right panel) further demonstrate that filaments identified on the $256^{3}$ grid exhibit more extended radial distributions compared to those from the $512^{3}$ grid. This indicates that grid resolution has a non-negligible impact on the inferred radial structure of filaments.

Fig.~\ref{fig:profiles_all_smooth} shows the radial profiles of DM and gas filaments extracted from the $512^{3}$ grid, with Gaussian smoothing scales of 68, 137, 273, and $410\,\mathrm{kpc}\,h^{-1}$. 
Increasing the smoothing scale results in systematically denser filaments. The normalized profiles further indicate that larger smoothing scales produce more extended filament profiles. This trend arises because increased smoothing suppresses small-scale structures, thereby enhancing the prominence of larger scale features.
In addition, gas profiles are consistently broader and less centrally concentrated than their DM counterparts, and this behaviour persists across all smoothing scales.
To further examine the robustness of our results against the choice of cut threshold, we also measure the radial profiles using a relatively higher cut threshold of $\sigma_{\rm p}=2.1$ for both DM and gas. The corresponding results are presented in Appendix~\ref{appendix:Rf_sigma_p} (Figs.~\ref{fig:fig4_appendix} and \ref{fig:fig5_appendix}).

From the analysis of the effects of varying $\sigma_{\rm p}$ values, grid resolutions, and smoothing scales, several trends can be identified.
Changing the $\sigma_{\rm p}$ values selects filaments with different characteristic densities, while having only a limited impact on their radial shapes, as indicated by the normalized profiles.
In contrast, grid resolution has a stronger effect on the inferred filament profiles. In particular, lower resolution tends to introduce a more pronounced core-like feature in the central regions.
The smoothing scale also has a strong influence, with larger smoothing scales leading to filaments that are both denser and more extended.
Despite these variations, one result remains consistent: gas filaments exhibit more extended radial profiles than their DM counterparts. 
This difference is unlikely to arise from the gas Voronoi cells. 
As shown in Fig.~\ref{fig:gas_cell_radius}, the gas cell radius is typically below $10\,\mathrm{kpc}\,h^{-1}$ within $100\,\mathrm{kpc}\,h^{-1}$ of filament spines and remains below $20\,\mathrm{kpc}\,h^{-1}$ at larger distances. 
These scales are smaller than the grid resolutions adopted in this work (68 and $137\,\mathrm{kpc}\,h^{-1}$). 
Therefore, the systematically broader gas filament profiles are unlikely to be an artefact of the adaptive gas cell sizes. 

\subsection{Radial density profiles along filaments}
\label{sec:fil_profile_regions}

Filaments are not themselves a uniform environment. Nodes are located at the intersections of multiple filaments and correspond to local maxima in the density field, typically associated with dense galaxy clusters or groups. Saddle regions lie along the filament between two nodes and are characterized by a change in the direction of the density gradient. In saddles, the matter distribution exhibits anisotropic behaviour, since matter flows in from the surrounding lower density environment perpendicular to the filament axis, and then flows along the filament spine toward the nodes. 
Therefore, we expect the radial profiles of filaments to vary depending on the location along their spine. 
To compute radial profiles along filaments, we classify the segments of each filament into node, saddle, and in-between regions.
Node segments are defined as those lying within the $R_{200}$ of haloes located at the node positions. Each filament contains at least two node segments, corresponding to its two endpoints. In cases where the halo associated with a node has a large $R_{200}$, multiple consecutive segments along the filament spine may be classified as node segments.
Saddle segments are defined as the two segments directly connected to the saddle point. The remaining segments are classified as in-between segments, representing the regions between nodes and saddles along the filament spine.
For each extracted filament, all segments are assigned to one of these three regions, and radial density profiles are computed separately for the node, saddle, and in between regions.

Using normalized density fields of DM and gas constructed on $512^{3}$ grids and smoothed with a Gaussian kernel of $137\,\mathrm{kpc}\,h^{-1}$, we adopt $\sigma_{\mathrm{p,DM}}=0.7$ and $\sigma_{\mathrm{p,gas}}=0.6$ for the extraction of DM and gas filaments, respectively. These relatively low cut thresholds provide sufficient number of filament segments, particularly near saddles, enabling robust measurements of radial density profiles in node, saddle, and in-between regions.

Fig.~\ref{fig:nsb_profile} presents the radial density profiles of filaments traced by DM and gas, divided into the three regions.
The left panel shows that the result from the previous section, that DM filaments are denser than gas filaments, continues to hold across all three regions. In addition, the node regions display the highest central densities for all tracers, since they are related to high density galaxy groups. In contrast, the saddle regions show the lowest densities, since matter in this region flows to their neighboring nodes. To emphasize the filaments' geometrical shapes, the right panel presents normalized radial density profiles. Node regions exhibit the steepest and most centrally concentrated profiles. Saddle regions display the puffiest profiles, suggesting a more extended matter distribution. 
Notably, density profiles within saddle regions do not drop to zero at large radii, reflecting the more diffuse nature of matter in these regions and highlights the anisotropic accretion processes shaping filament structure \citep[e.g.][]{Kraljic+2019}.
We also adopt a relatively higher persistence threshold of $\sigma_{\rm p}=2.1$ for both DM and gas. The resulting profiles are broadly consistent with those obtained using the fiducial thresholds, as shown in Appendix~\ref{appendix:Rf_sigma_p} (Fig.~\ref{fig:fig6_appendix}).

\begin{figure}
    \centering
    \includegraphics[width=\columnwidth]{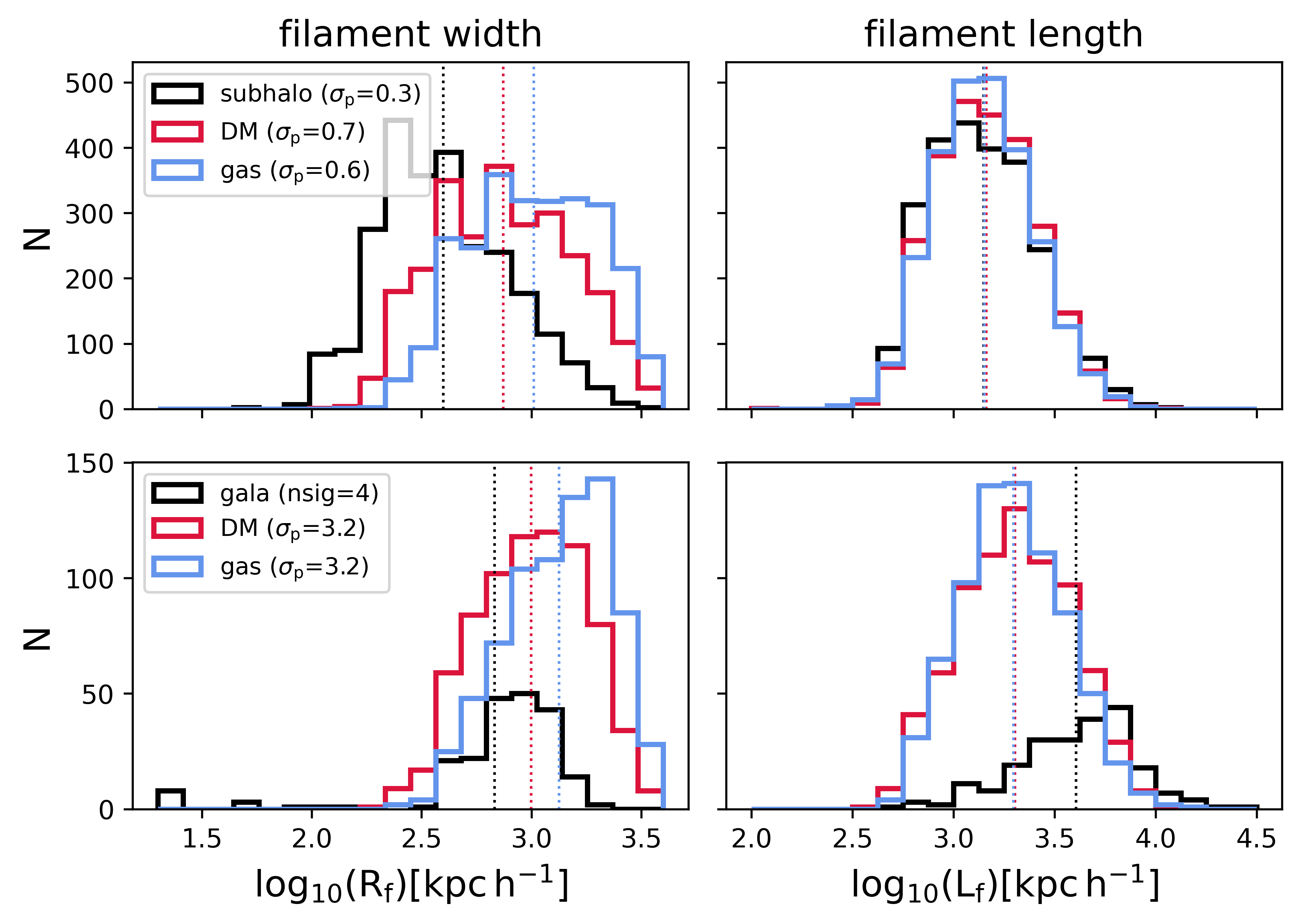}
    \caption{Distribution of filament widths and lengths. The top row compares subhalo (black), DM (red), and gas (blue) filaments, while the bottom row compares galaxy (black), DM (red), and gas (blue) filaments. The left and right panels show the width and length distributions, respectively. Vertical lines indicate the median values of each distribution.
    Overall, gas filaments are the widest, while galaxy filaments are the longest.}
    \label{fig:width_length}
\end{figure}

\begin{figure*}
    \centering
    \includegraphics[width=\textwidth]{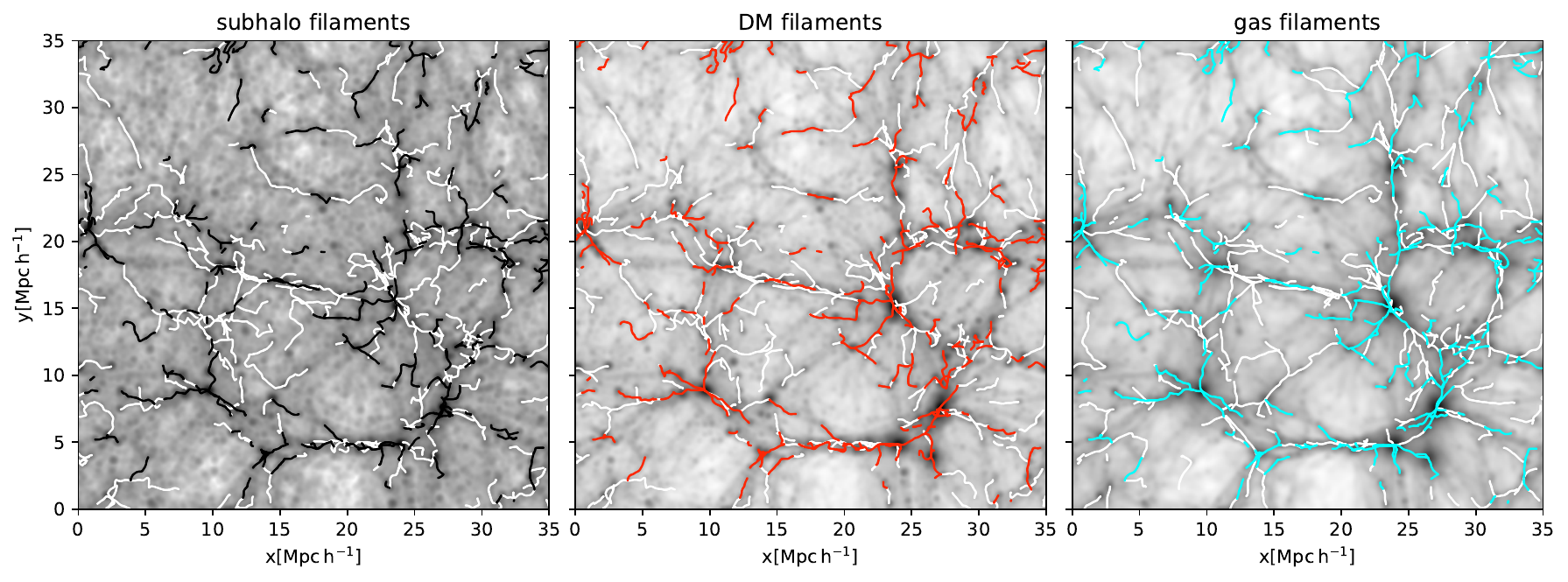}
    \caption{Matched and unmatched filaments overlaid on the corresponding normalized density fields.
    Matching is performed among subhalo, DM, and gas filaments with $\sigma_{\rm p}$ values of 0.3, 0.7, and 0.6, respectively.
    All panels show filamentary structures projected within a slice of thickness $\sim 7\, \mathrm{Mpc}\,h^{-1}$. 
    The matching between subhalo, DM, and gas filaments is performed using a matching radius is $1\,R_{\mathrm{f}}$. 
    The left panel shows subhalo filaments overlaid on the subhalo normalized density field. Black lines denote matched filaments, and white lines indicate unmatched filaments.
    The middle panel shows DM filaments overlaid on the DM density normalized density field. Red lines denote matched filaments, and white lines denote unmatched filaments.
    The right panel shows gas filaments overlaid on the gas normalized density field. Blue lines denote matched filaments, and white lines denote unmatched filaments. Overall, nearly half of the filaments are matched.}
    \label{fig:m_um_fila_on_df}
\end{figure*}

\begin{figure*}
    \centering
    \includegraphics[width=\textwidth]{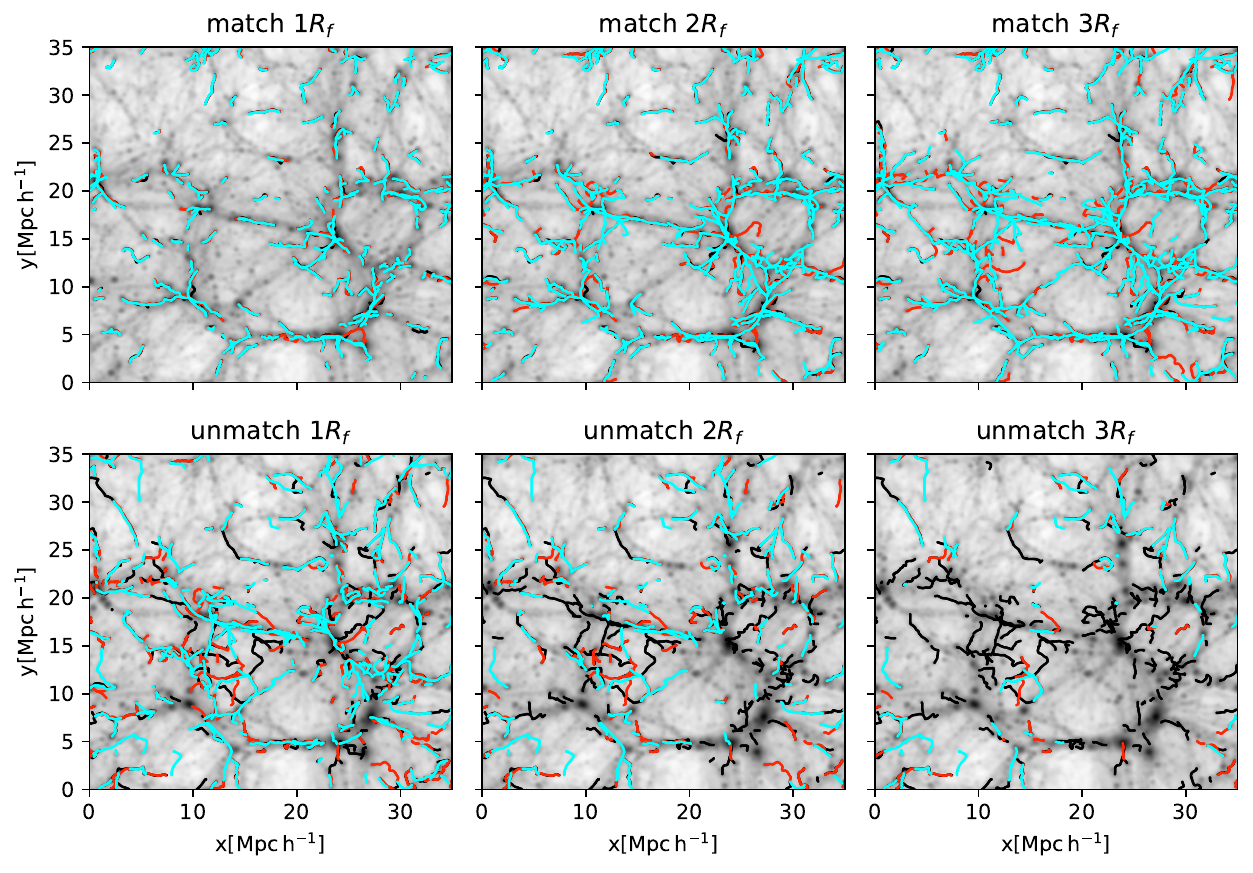}
    \caption{Matched and unmatched filaments classified by three matching radii of 1, 2, and $3\,R_{\mathrm{f}}$ overlaid on the corresponding normalized density fields. Matching is performed among subhalo, DM, and gas filaments with $\sigma_{\rm p}$ values of 0.3, 0.7, and 0.6, respectively.}
    All panels show filamentary structures projected within a slice of thickness $\sim 7\,\mathrm{Mpc}\,h^{-1}$. The matching radius is $1\,R_{\mathrm{f}}$.
    The first and second rows show matched and unmatched filaments, respectively. 
    Subhalo, DM, gas filaments are colored in black, red, and cyan.
    Overall, the number of matched filaments increases with increasing matching radius.
    \label{fig:m_um_6_panels}
\end{figure*}

\subsection{Filament lengths and widths}
\label{sec:fil_length_and_width}

We compute the lengths and widths of gas, DM, and subhalo filaments according to the methodology in Sect.~\ref{sec:filament_width}. 
For each filament population, the width is measured using the corresponding tracer distribution, i.e. gas cells for gas filaments, DM particles for DM filaments, and subhaloes for subhalo filaments.

These filaments are extracted from $512^{3}$ grids with a smoothing scale of $137\,\mathrm{kpc}\,h^{-1}$, adopting $\sigma_{\rm p,DM}=0.7$, $\sigma_{\rm p,gas}=0.6$, and $\sigma_{\rm p,subhalo}=0.3$, respectively. 
This process results in a sufficient and nearly identical number of filaments, with 2555, 2561, and 2577 subhalo, DM, and gas filaments, respectively.
The top panel of Fig.~\ref{fig:width_length} shows the lengths (left panel) and widths (right panel) of filaments traced by subhalos (black), DM (red), and gas (blue), with vertical lines indicating the median values. Gas filaments are systematically the thickest, whereas subhalo filaments are the thinnest. Filament lengths are comparable across subhalos, DM, and gas tracers.

\subsection{Matched and unmatched filaments}\label{sec:prop_matched_unmatched}

Although Table~\ref{tab:dm_gas_all_cuts} shows that it is possible to construct pairs of filament networks in the gas/DM fields that have similar numbers of filaments, Fig.~\ref{fig:filaments_on_field_three} reveals that they do not always trace the same physical structures. In this section, we use the three-way matching scheme presented in Sect.~\ref{sec:three-way-match} to construct a sample of filaments that are matched across gas, DM and subhalo filaments and study the properties of both matched and unmatched filaments. 

We adopt cut thresholds that ensure an adequate sample size for analyzing filament properties, yielding 2561 DM, 2577 gas, and 2555 subhalo filaments (Table~\ref{tab:grid_size_and_smoothing}). Using matching radii of 1, 2, and $3\,R_{\mathrm{f}}$, we find that 51\%, 63\%, and 70\% of subhalo filaments, respectively, can be matched with the corresponding DM and gas filaments.

Fig.~\ref{fig:m_um_fila_on_df} compares matched and unmatched filaments ($1\,R_{\mathrm{f}}$ matching radius) across the subhalo (left), DM (middle), and gas (right) normalized density fields. Matched filaments are shown in black, red, and cyan, respectively, with unmatched filaments in white. The visual comparisons highlight key morphological differences across tracers. Because the subhalo field is sparse and dominated by discrete density peaks, its filaments follow complex, winding paths. In contrast, the smoother and more continuous gas distribution produces visibly straighter and more coherent filamentary structures.
In addition, matched filaments are preferentially located in denser regions, whereas unmatched filaments are more commonly found in lower-density environments.

Fig.~\ref{fig:m_um_6_panels} shows matched and unmatched filaments on a three-way match across DM, gas and subhalos, and classified according to different matching radii of 1, 2, and $3\,R_{\mathrm{f}}$. The first and second rows correspond to matched and unmatched filaments, respectively.
In these maps, filaments extracted from the subhalo, DM, and gas distributions are shown in black, red, and cyan, respectively. 
As the matching radius increases, the number of matched filaments grows, but the overall quality of the matching decreases. This suggests that a radius of $1\,R_{\mathrm{f}}$ provides an optimal balance between the number of matches and their reliability.

\subsubsection{Length and width of matched and unmatched filaments}

\begin{figure*}
    \centering
    \includegraphics[width=\textwidth]{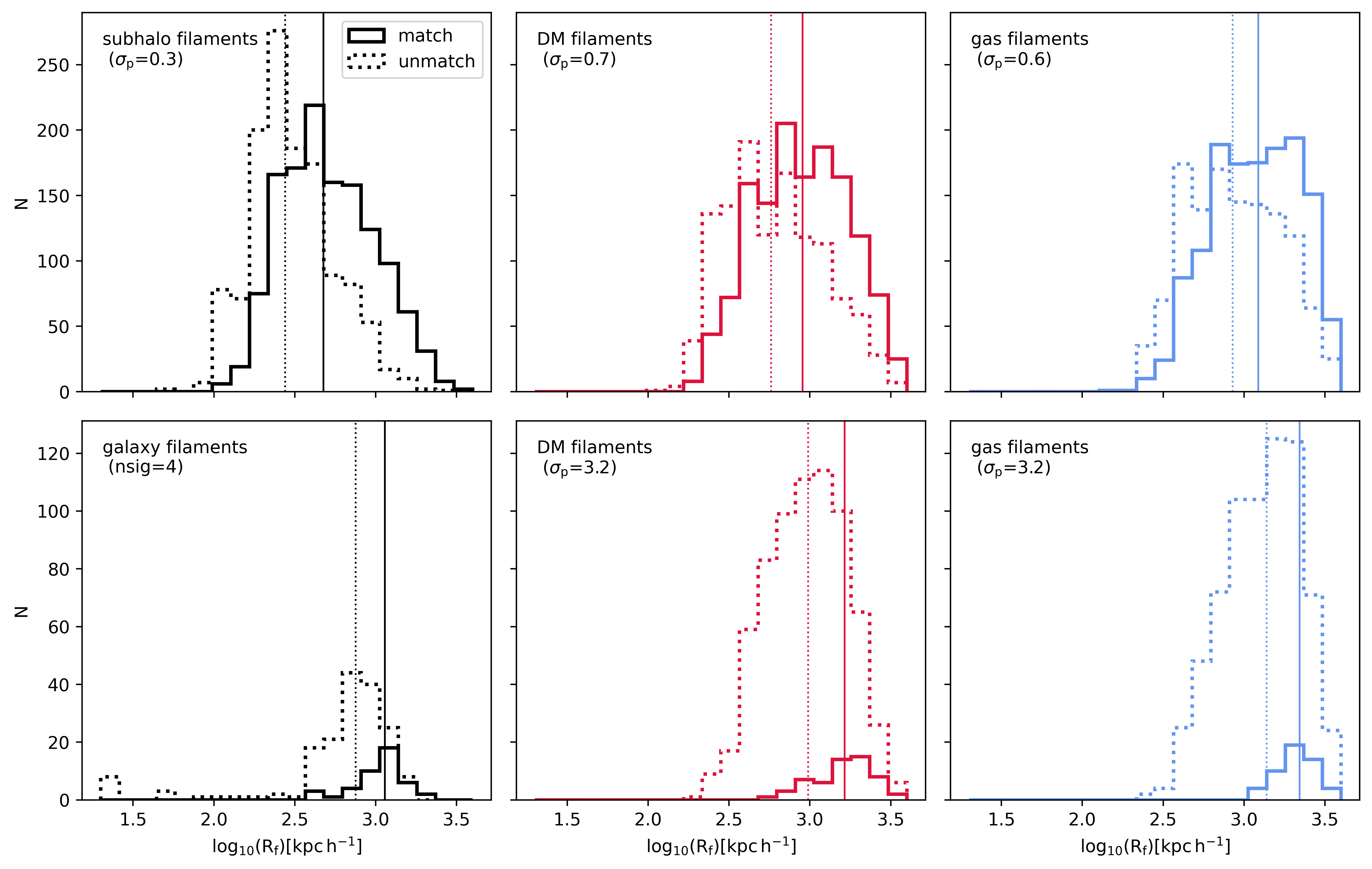}
    \caption{Distribution of filament widths for matched and unmatched filaments. Matching radius is $1\,R_{\mathrm{f}}$. The first, second, and third panels correspond to subhalo, DM, and gas filaments, respectively, with matched and unmatched filaments shown as solid and dotted lines. Vertical lines indicate the median values. Overall, matched filaments are wider than unmatched filaments.}
    \label{fig:width}
\end{figure*}

\begin{figure*}
    \centering
    \includegraphics[width=\textwidth]{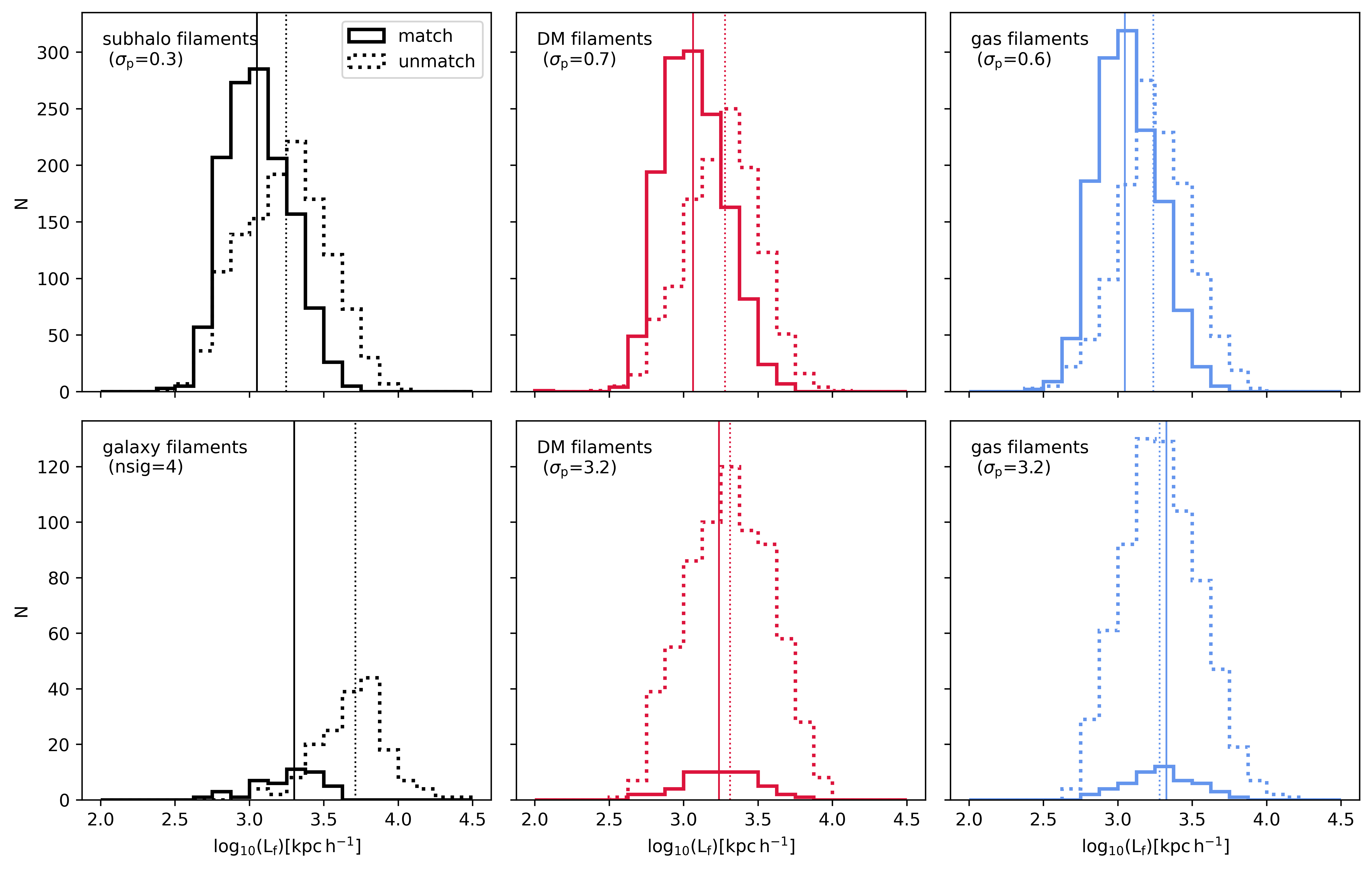}
    \caption{Distribution of filament lengths for matched and unmatched filaments. Matching radius is 1 $R_{f}$. The first, second, and third panels correspond to subhalo, DM, and gas filaments, respectively, with matched and unmatched filaments shown as solid and dotted lines. Vertical lines indicate the median values. Overall, matched filaments are shorter than unmatched filaments.}
    \label{fig:length}
\end{figure*}

To further investigate the properties of matched and unmatched filaments, Fig.~\ref{fig:width} and Fig.~\ref{fig:length} show the distributions of filament widths and lengths, respectively.
As shown in the first row of Fig.~\ref{fig:width}, the median widths of matched filaments are 475, 899, and $1225\,\mathrm{kpc}\,h^{-1}$ for subhalo, DM, and gas filaments, respectively, while those of unmatched filaments are 275, 575, and $850\,\mathrm{kpc}\,h^{-1}$.
Similarly, Fig.~\ref{fig:length} shows the filament length distributions. The median lengths of matched filaments are 1118, 1154, and $1113\,\mathrm{kpc}\,h^{-1}$ for subhalo, DM, and gas filaments, respectively, whereas unmatched filaments have larger median lengths of 1762, 1892, and $1727\,\mathrm{kpc}\,h^{-1}$.
The matched filaments tend to be thicker and shorter than the unmatched filaments, regardless of whether they are traced by subhalos, DM, or gas distributions. This trend is consistent across all three types of filaments.
The larger widths of matched filaments are expected, as the matching scheme identifies filaments within a predefined matching radius of $1\,R_{\mathrm{f}}$. 
Since filament width and length are anti-correlated, the shorter lengths of matched filaments can be understood as a consequence of their larger widths.

\subsubsection{Radial profiles of matched and unmatched filaments}

\begin{figure*}
    \centering
    \color{black}
    \includegraphics[width=\textwidth]{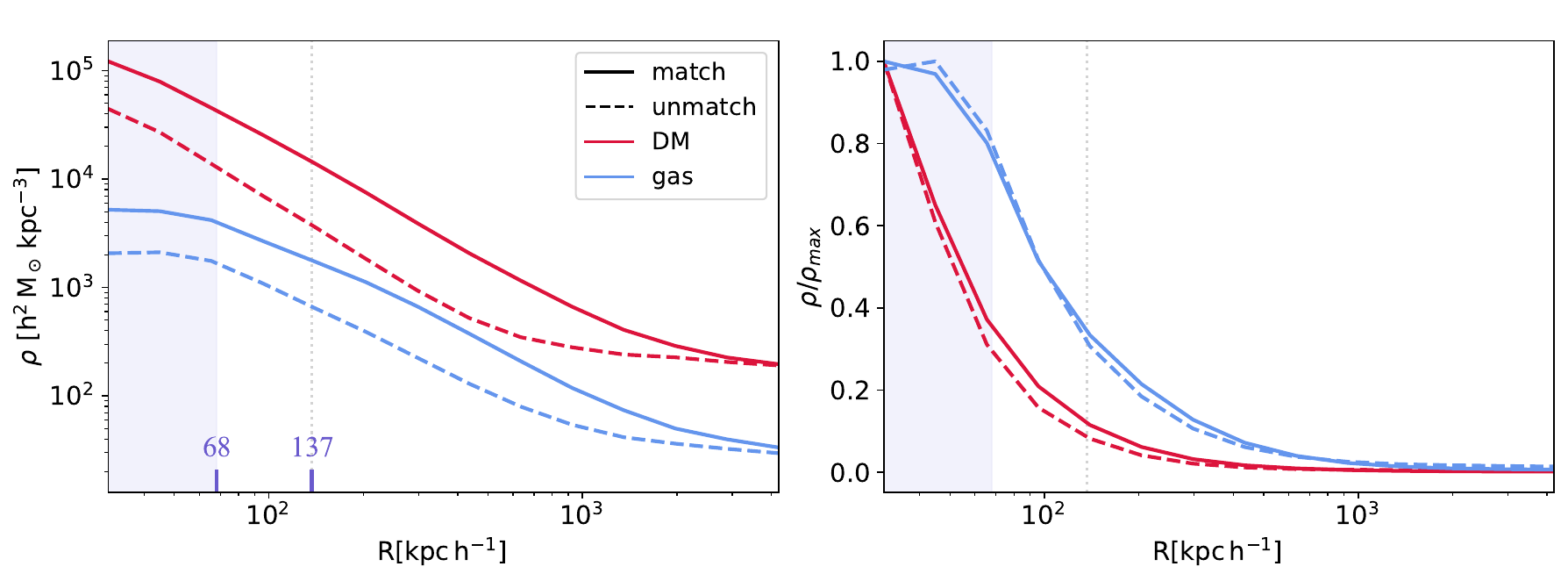}
    \caption{Radial density profiles of matched and unmatched filaments. 
    Matching is performed among subhalo, DM, and gas filaments with $\sigma_{\rm p}$ values of 0.3, 0.7, and 0.6, respectively. Matching radius is $1\,R_{\mathrm{f}}$. The left panel shows the radial density profiles, and the right panel shows the normalized profiles. Red color corresponds to DM and blue color corresponds to gas. Solid lines denote matched filaments and dotted lines represent unmatched filaments.
    Overall, matched filaments are denser and slightly more extended than unmatched filaments.}
    \label{fig:m_um_profile}
\end{figure*}

Fig.~\ref{fig:m_um_profile} shows the DM and gas radial density profiles of matched and unmatched filaments.
From the absolute density profiles in the left panel, we find that the matched filaments have higher densities compared to the unmatched filaments. 
From the normalized profiles in the right panel, we find that the matched filaments tend to be slightly more extended than the unmatched filaments. Although this difference is relatively modest, it suggests that matched filaments are associated with the denser and more prominent structures in the cosmic web, regardless of whether they are traced by galaxies, DM, or gas, consistently with the previously reported length and width distributions.

%\newpage
\section{Galaxy property gradients relative to filament Proximity}
\label{sec:galaxy_properties}

\begin{figure}
    \centering
    \includegraphics[width=\columnwidth]{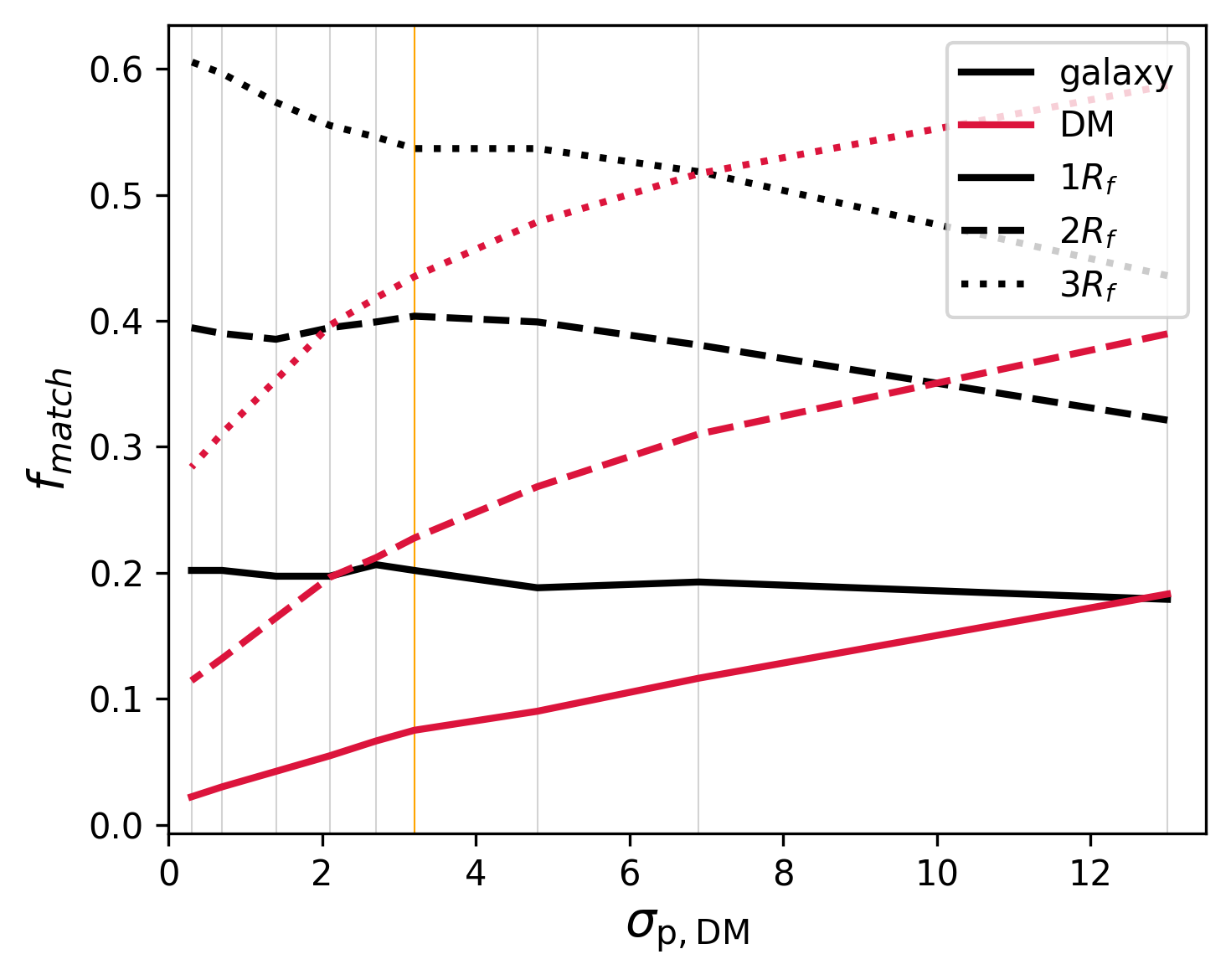}
    \caption{Match fraction as a function of $\sigma_{\mathrm{p,DM}}$. The red color shows the DM match fraction, and the black color indicates the galaxy match fraction. Solid, dashed, and dotted lines correspond to matching radii of 1, 2, and $3\,R_{\mathrm{f}}$, respectively. The nine vertical grey lines indicate the $\sigma_{\mathrm{p,DM}}$ values listed in Table~\ref{tab:dm_gas_all_cuts}. The orange vertical line highlights the  $\sigma_{\rm p,DM} = 3.2$, used for matching with galaxy filaments.
    As the $\sigma_{\mathrm{p,DM}}$ increases, the match fraction decreases for DM filaments but increases for galaxy filaments.}
    \label{fig:match_calibration_cut_values}
\end{figure}

\begin{figure*}
    \centering
    \includegraphics[width=\textwidth]{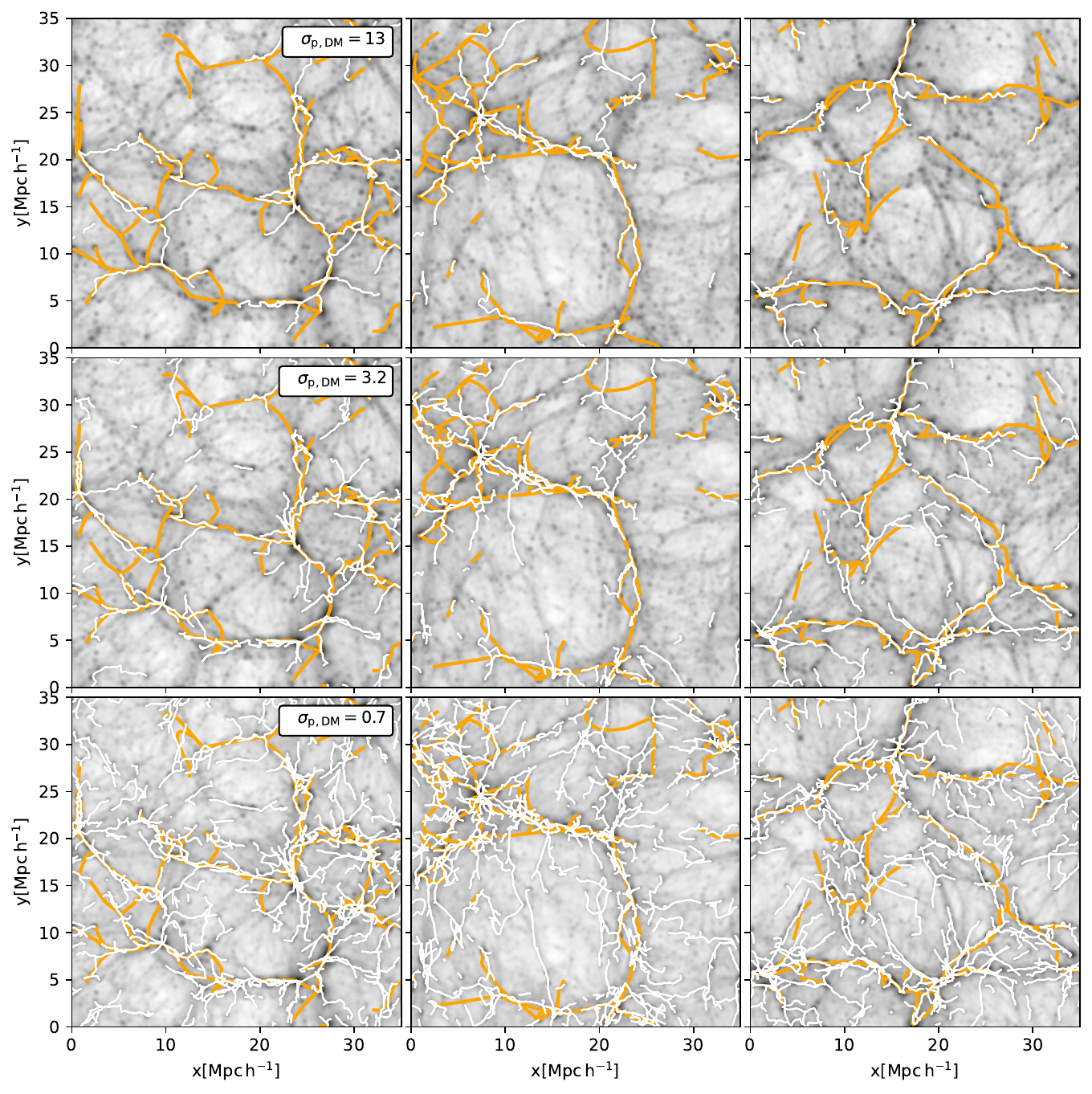}
    \caption{Galaxy and DM filaments overlaid on the DM density fields. Galaxy filaments identified directly from the discrete galaxy distribution using Delaunay tessellation with $\texttt{nsig}=4$, yielding 218 filaments.
    All panels show filamentary structures projected within a slice of thickness $\sim 7\, \mathrm{Mpc}\,h^{-1}$.
    The top, middle, and bottom rows correspond to DM filaments extracted with $\sigma_{\rm p,DM}=13$, 3.2, and 0.7, respectively.
    Yellow lines denote galaxy filaments, and white lines indicate DM filaments.
    As $\sigma_{\rm p,DM}$ decreases, more DM filaments are identified. To match the 218 galaxy filaments, $\sigma_{\rm p,DM}=13$ identifies too few filaments, while $\sigma_{\rm p,DM}=0.7$ identifies too many. The value of $\sigma_{\rm p,DM}=3.2$ strikes a balance. }
    \label{fig:density_field_with_filaments}
\end{figure*}

\begin{figure*}
    \centering
    \color{black}
    \includegraphics[width=\textwidth]{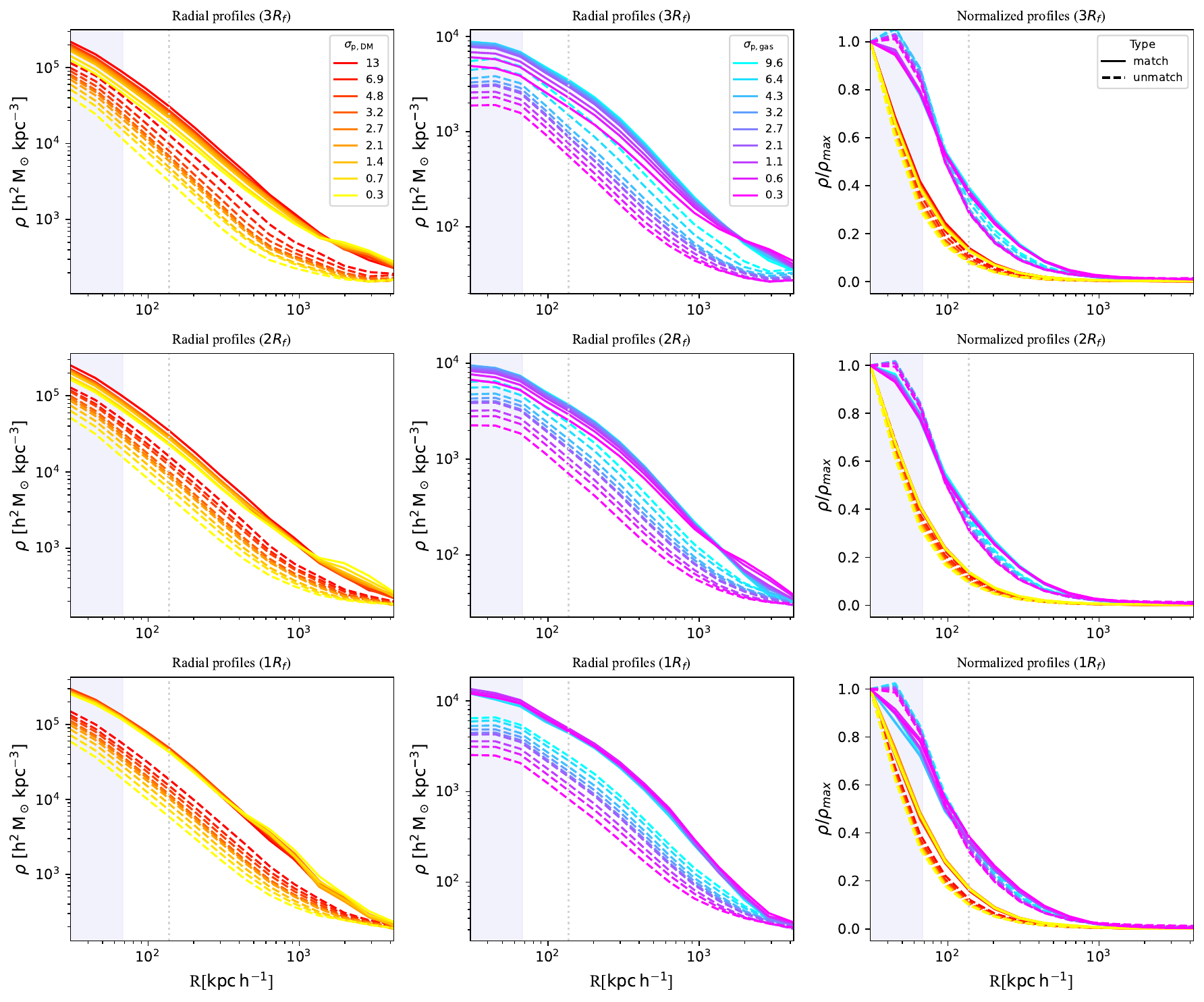}
    \caption{Filament radial profiles of DM and gas obtained from a range of cut thresholds. DM (gas) filaments are separated into matched and unmatched samples by applying a matching scheme between galaxy filaments and DM (gas) filaments, using matching radii of 3, 2, and $1\,R_{\mathrm{f}}$. Matched filaments are shown with solid lines, and unmatched filaments with dashed lines. The autumn colormap (red-to-orange) corresponds to the DM radial density profiles for 9 different cut thresholds, while the cool colormap (blue-to-magenta) corresponds to the gas profiles for 9 different cut thresholds. The first column shows DM radial density profiles, the second column shows gas radial density profiles, and the third column shows the normalized radial profiles of both DM and gas. The top, middle, and bottom panels correspond to matching radii of 3, 2, and $1\,R_{\mathrm{f}}$, respectively.
    As the matching radius decreases, the distinction between matched and unmatched filaments becomes more pronounced.}
    \label{fig:dm_gas_profiles_all_cuts}
\end{figure*}

\begin{figure*}
    \centering
    \includegraphics[width=\textwidth]{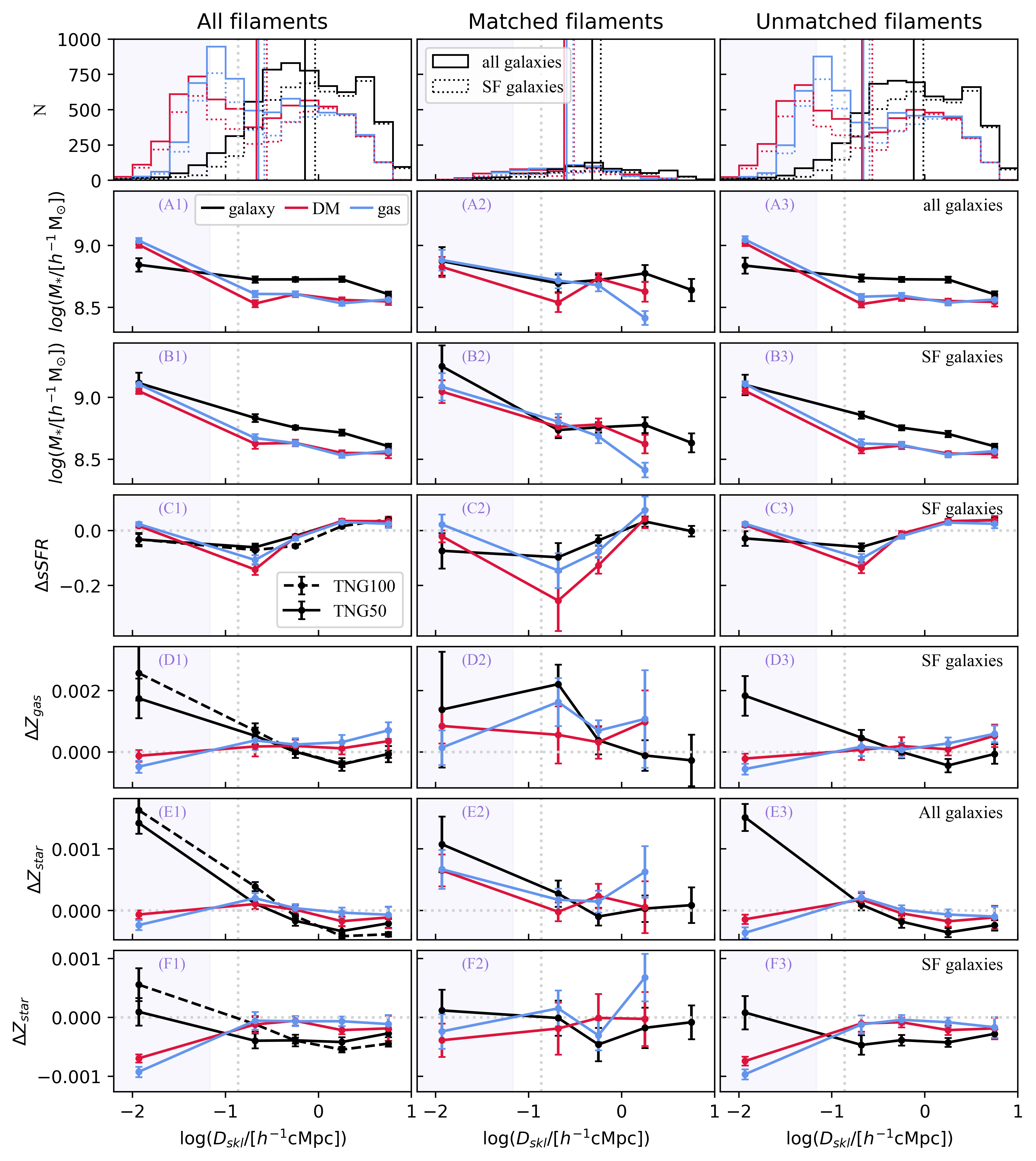}
    \caption{Galaxy properties as a function of the absolute distance to the filament spine. 
    In each row, the left, middle, and right panels correspond to all filaments, matched filaments (matching radius is $1\,R_{\mathrm{f}}$), and unmatched filaments, respectively. 
    Black, red, and blue colors represent galaxy, DM, and gas filaments. 
    The shaded region indicates the grid size ($68\,\mathrm{kpc}\,h^{-1}$), while the vertical grey dotted line marks the smoothing scale ($137\,\mathrm{kpc}\,h^{-1}$).
    The first row shows the distance distributions of all galaxies (solid step histograms) and SF galaxies (dotted step histograms), together with their median values. 
    The second and third rows show the stellar mass--distance relations for all galaxies and SF galaxies, respectively. 
    The fourth row presents the relation between sSFR residuals and distance to the filament spine for SF galaxies. 
    The fifth row shows the relation between gas metallicity residuals and filament distance for SF galaxies. 
    The sixth and seventh rows show the stellar metallicity residual--distance relations for all galaxies and SF galaxies, respectively.
    The dashed black lines denote results from the TNG100-1 simulation. In this case, both filament identification and galaxy property analyses are based on galaxies with 
    $M_{*}>10^{9}\,\mathrm{M}_{\odot}\,h^{-1}$, whereas a threshold of $M_{*}>10^{8}\,\mathrm{M}_{\odot}\,h^{-1}$ is adopted for TNG50-1.}
    \label{fig:abs_distance}
\end{figure*}

\begin{figure*}
    \centering
    \includegraphics[width=\textwidth]{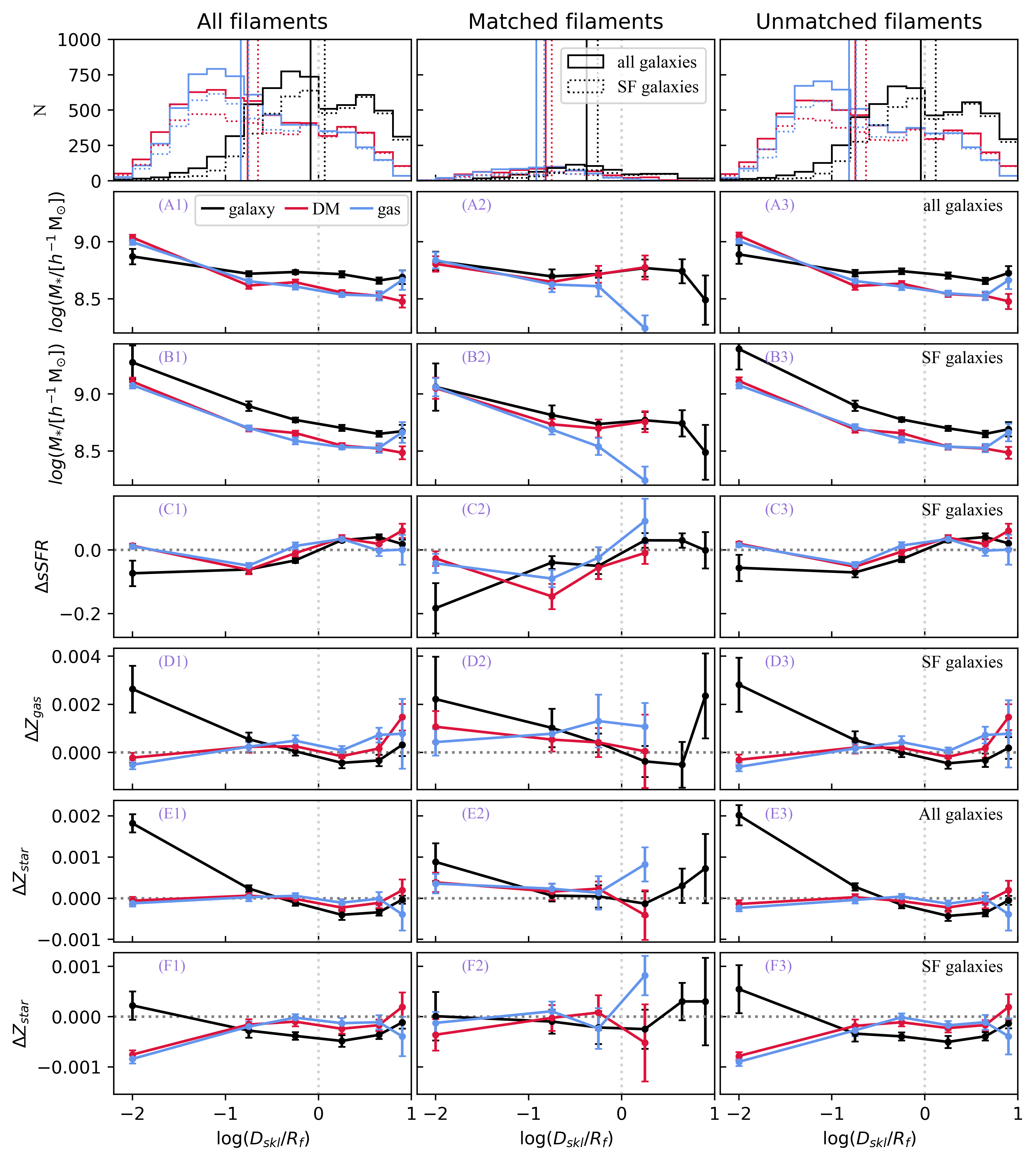}
    \caption{As in Fig.~\ref{fig:abs_distance}, but as a function of the normalized distance to the filament spine, $D_{\mathrm{skl}}/R_{\mathrm{f}}$, where $R_{\mathrm{f}}$ is the filament width. The vertical grey line marks $D_{\mathrm{skl}}/R_{\mathrm{f}}=1$.}
    \label{fig:nor_distance}
\end{figure*}

In this section, we investigate the relationships between galaxy properties and their distance to filaments. We focus on the following galaxy properties: stellar mass, specific star formation rate (sSFR), and metallicity for both stellar and gas components. 
We analyze these properties as a function of both normalized distance ($D_{\mathrm{skl}}/R_{\mathrm{f}}$) and absolute distance ($D_{\mathrm{skl}}$) to galaxy, gas and DM filaments, and considering both matched and unmatched filaments. Our goal is to compare the impact of different filament types on galaxy properties.

Galaxy filaments are extracted following the methodology detailed in Sect.~\ref{sec:filament_extraction}, 
namely using tracers with a stellar mass $M_* > 10^8\,\mathrm{M}_{\odot}\,h^{-1}$ and a persistence of $4\sigma$, which yields a network of 218 filaments.
We recall that the galaxy filament network is fixed, set to what might be achieved with the DESI Bright Galaxy Survey \citep{Hahn+2024}.
Following the methodology in Sect.~\ref{sec:three-way-match}, we match this fixed network to DM or gas filaments extracted at various cut thresholds, as detailed in the next section. 
For the final matching analysis, we adopt the galaxy filament network identified with a persistence of $4\sigma$, and the DM and gas filament networks identified with $\sigma_{\rm p}=3.2$, comprising 218, 747, and 755 filaments, respectively.

\subsection{Calibration of the matching scheme}\label{sec:matching_calibration}

We denote the fraction of galaxy filaments that are matched with a DM filament as $f_{\mathrm{match, gal+DM}}$, and the fraction that is matched with a gas filament as $f_{\mathrm{match, gal+gas}}$. Since $f_{\mathrm{match, gal+DM}}$ and $f_{\mathrm{match, gal+gas}}$ are very similar, and $f_{\mathrm{match, DM+gas}}$ is high, we will focus on the matching between galaxy filaments and DM filaments.
As $\sigma_{\mathrm{p,DM}}$ decreases, more DM filaments are extracted.
Consequently, the matched fraction of galaxy filaments initially increases (see the black lines in Fig.~\ref{fig:match_calibration_cut_values}).
However, as $\sigma_{\mathrm{p,DM}}$ continues to decrease, the behavior of $f_{\mathrm{match, gal+DM}}$ depends on the value of $R_{\mathrm{f}}$.
For a matching radius of $1\,R_{\mathrm{f}}$, the galaxy matched fraction remains around $\sim 0.2$, indicating that it has reached a plateau. This suggests that adopting too low a cut threshold leads to an overabundance of DM filaments, many of which do not correspond to galaxy filaments. Therefore, $f_{\mathrm{match, gal+DM}}$ does not increase, even though there are more DM filaments. A similar plateau is reached for a matching radius of $2\,R_{\mathrm{f}}$, around the value $\sigma_{\mathrm{p,DM}}=3.2$ (marked by the yellow line). In contrast, for a matching radius of $3\,R_{\mathrm{f}}$, the galaxy match fraction continues to increase as $\sigma_{\mathrm{p,DM}}$ decreases. This may indicate that a $3\,R_{\mathrm{f}}$ matching radius is too permissive and 
that the match fraction increases with decreasing $\sigma_{\mathrm{p,DM}}$ simply due to spurious matches.

Fig.~\ref{fig:match_calibration_cut_values} also highlights the fraction of matched DM filaments (red lines). In this case, all three matching radii show a continuous decrease with decreasing $\sigma_{\mathrm{p,DM}}$, indicating that most filaments introduced with decreasing $\sigma_{\mathrm{p,DM}}$ lack counterparts in
%are not matched to the 
fixed galaxy filament skeleton.

Fig.~\ref{fig:density_field_with_filaments} visually illustrates this effect by contrasting DM and galaxy filaments using $\sigma_{\mathrm{p,DM}}=$ 13, 3.2, and 0.7. 
As shown, the galaxy filaments are relatively continuous and spatially extended. In contrast, the DM filaments are more curved and fragmented, exhibiting additional branches but failing to fully trace the regions spanned by the galaxy filaments.
Decreasing the cut thresholds for the DM results in an increasing number of DM filaments, but these are not matched by galaxy filaments. The $\sigma_{\mathrm{p,DM}}=3.2$ strikes a balance between the matching fraction and the number of filaments and matches the region where $f_{\mathrm{match, gal+DM}}$ plateaus in Fig.~\ref{fig:match_calibration_cut_values}. Therefore, we perform the subsequent analysis of matched and unmatched filaments based on this sample. We use the equivalent threshold for gas filaments, $\sigma_{\mathrm{p,gas}}=3.2$, which results in 755 filaments (see Table~\ref{tab:dm_gas_all_cuts}).

We study the impact of matching radius and cut threshold value on the matched filaments in more detail by looking at the radial profiles. Fig.~\ref{fig:dm_gas_profiles_all_cuts} shows the radial and normalized profiles of DM and gas filaments obtained by using the set of cut thresholds pairs listed in Table~\ref{tab:dm_gas_all_cuts} and three matching radii. 
As expected, matched and unmatched filaments differ significantly in both density and shape. Across all persistence values and matching radii, matched filaments consistently exhibit higher central densities than unmatched filaments, for both DM and gas filaments. As the cut threshold decreases, filaments tend to have lower densities, and their radial profiles become less extended. Furthermore, matched filaments are generally broader than unmatched filaments. 

The impact of the choice of matching radius is also apparent in Fig.~\ref{fig:dm_gas_profiles_all_cuts}. Choosing $1\,R_{\mathrm{f}}$ results in a network of DM or gas filaments matched to galaxy filaments that has little dependence on the cut threshold. In other words, increasing the number of gas or DM filaments does not result in a set of matched filaments with differing density profiles. With a matching radius of $3\,R_f$, however, decreasing the cut threshold leads to a higher matched fraction (as already seen in Fig.~\ref{fig:match_calibration_cut_values}) but the newly matched DM and gas filaments exhibit lower densities. This reinforces our findings in Section \ref{sec:relation} on the unsuitability of a $3\,R_{\mathrm{f}}$ matching radius. 

To summarise the outcome of our calibration of the matching scheme between galaxies and DM or gas: we will use DM filaments chosen with a cut threshold of 47, and the matching will be performed within a $1\,R_{\mathrm{f}}$ radius. For gas, we adopt the equivalent cut threshold of 30. These choices of \texttt{cut} values correspond to $\sigma_{\rm p} = 3.2$. 
Specifically, the numbers of galaxy, DM, and gas filaments are 218, 747, and 755, respectively (see Table~\ref{tab:dm_gas_all_cuts}). As shown in Fig.~\ref{fig:density_field_with_filaments}, DM filaments are more fragmented than galaxy filaments. As a result, we require more DM filaments to trace the same large-scale structures identified by a single galaxy filament. This results in a relatively poor matching between galaxy filaments and their DM/gas counterparts. Our matching scheme has therefore inherent limitations, as it identifies matched structures based on the spatial correspondence of critical points. As discussed in Sect.~\ref{sec:prop_matched_unmatched}, subhalo filaments show substantially better correspondence with both DM and gas filaments.

The length and width distributions of galaxy, DM, and gas filaments are presented in the second row of Fig.~\ref{fig:width_length}.
The widths of the galaxy filaments are calculated using all subhaloes and are therefore systematically smaller than those of the DM and gas filaments. In contrast, the galaxy filaments are generally longer than the DM and gas filaments.
Throughout this section, the $1\,R_{\mathrm{f}}$ matching radius is defined relative to the radius of galaxy filaments. This criterion is more stringent than using the radii of the DM or gas filaments because galaxy filaments are significantly narrower.
The second row of Fig.~\ref{fig:width} compares the widths of the matched and unmatched filaments. The matched filaments are systematically wider than the unmatched filaments.
The second row of Fig.~\ref{fig:length} compares the lengths of the matched and unmatched filaments. For the galaxy filaments, the matched filaments are significantly shorter than the unmatched filaments. This is a result of the different topology of the DM and galaxy networks, which our matching scheme cannot overcome: because the DM network is more fragmented and we match filaments based on their critical points, only short galaxy filaments are matched. In contrast, for the DM and gas filaments, the difference in length between the matched and unmatched filaments is much less pronounced.

\subsection{Galaxy property--distance relation}
\label{sec:relation}

To investigate galaxy properties as a function of the distance to filaments, we use the ``all galaxies'' sample, which contains 6212 galaxies, and the ``SF galaxies'' sample, which contains 5066 galaxies. The selection procedure is as follows.
There are 7090 galaxies \footnote{For the analysis of galaxy properties, we restrict the sample to the 7090 galaxies with \texttt{SubhaloFlag}=1, which are considered to be of cosmological origin in IllustrisTNG.} with stellar masses $M_{*}>10^{8}\,\mathrm{M}_{\odot}\,h^{-1}$. To minimize the influence of group and cluster environments, we exclude galaxies located within the $R_{200}$ of haloes with $M_{200} > 10^{13}\,\mathrm{M}_{\odot}\,h^{-1}$. This results in a sample of 6212 galaxies, hereafter ``all galaxies'' sample. 
Out of 6212 galaxies, 5066 satisfy $\mathrm{SFR} > 0$, $u-g < 0.5$, and a total gas mass of $M_{\mathrm{gas}} > 0$, hereafter referred to as the ``SF galaxies'' sample.
The latter criterion is required for the gas metallicity analysis, as some SF galaxies contain no gas.

For each of the 6212 all galaxies and 5066 SF galaxies, we identify the nearest filament. Each galaxy is then classified as belonging to the matched or unmatched sample according to whether its nearest filament is part of the matched or unmatched filament population, respectively.
Based on galaxy filaments, the matched and unmatched samples contain 761 (545) and 5451 (4521) all (SF) galaxies, respectively. Using DM filaments, the corresponding numbers are 697 (458) and 5515 (4608), while for gas filaments they are 668 (424) and 5544 (4642), respectively. 
Being able to compare trends using matched and unmatched filaments can, at least in principle, help us diagnose the reason behind potential differences in how galaxy properties respond to different types of filaments. From the results in Sections~\ref{sec:prop_matched_unmatched} and \ref{sec:matching_calibration}, we expect that a substantial population of the gas and DM unmatched filaments are too low density to have a match in galaxy filaments (see also Fig.~\ref{fig:density_field_with_filaments}). If  filaments of different density shape galaxy properties differently, we expect this difference to be diminished when we consider only matched filaments. However, it is also possible that proximity to the gas or DM spine is important, even for the densest filaments. The gas/DM spine is naturally less well traced by galaxy filaments. In that case, we would expect differences in galaxy properties with distance to different filaments to be preserved, even when analyzing matched filaments only.

We adopt both the absolute and the normalized distance to investigate galaxy properties relative to filaments. 
The absolute distance directly quantifies the relation between galaxy properties and the distance to the filament spine.
However, the filament boundary may be particularly important because galaxies entering filaments encounter unique environmental mechanisms. Among these, gas accretion becomes less efficient closer to filaments due to the high angular momentum supply at the vorticity-rich edge of filaments \citep{Song+2021}, alongside gas stripping. The latter process predominantly affects low-mass galaxies, which are more susceptible to gas removal due to their shallower gravitational potential wells and tidal effects \citep{Daria+2026}.
Therefore, we use normalized distance, defined as the absolute distance divided by the filament width, $D_{\rm{skl}}/R_{\mathrm{f}}$, where $D_{\rm{skl}}/R_{\mathrm{f}}=1$ denotes the filament boundary (see Sect.~\ref{sec:filament_width} for the computation of the filament width).
This allows us to investigate how galaxy properties vary as galaxies move from outside filaments, across the boundaries, and into the interior cores. 

\subsubsection{Distances to filaments}

In Fig.~\ref{fig:abs_distance}, the first row shows the histograms of the galaxy distance to all filaments (left panel), matched filaments (middle panel), and unmatched filaments (right panel). 
Solid and dotted step histograms represent the samples of all galaxies and SF galaxies, respectively.
Black, red, and blue histograms show the distributions of galaxy distances to galaxy, DM, and gas filaments, respectively. Black, red, and blue vertical lines indicate the medians of the distance distributions.
The shaded region marks the grid size of $68~\mathrm{kpc}\,h^{-1}$, and the vertical dotted grey line denotes the smoothing scale of $137~\mathrm{kpc}\,h^{-1}$. The left panel shows the distributions of galaxy distances to all filaments. A large fraction of galaxies reside within $\sim 137\,\mathrm{kpc}\,h^{-1}$ of the DM and gas filaments, whereas a much smaller fraction lie within the same distance from galaxy filaments.
This difference arises because the numbers of DM and gas filaments are significantly larger than those of galaxy filaments. 
The number of galaxy, DM, and gas filaments are 218, 747, and 755, respectively. 
As discussed above, a larger number of DM and gas filaments is required to fully trace the spatial regions occupied by galaxy filaments.
The middle panel shows the distribution of matched filaments. Using a matching radius of $1\,R_{\mathrm{f}}$, matched and unmatched filaments can be clearly distinguished based on their radial profiles (Fig.~\ref{fig:dm_gas_profiles_all_cuts}). 
Approximately 20\% of galaxy filaments and 7\% of DM filaments are classified as matched.
The right panel shows the distribution for unmatched filaments. The overall distributions are broadly similar to those shown in the left panel for the sample of all filaments.

Comparing the medians across all three panels reveals
that SF galaxies are systematically 
at greater distances from filaments relative to the full sample, irrespective of the filament tracer.
When focusing on galaxy filaments, the median distance to matched filaments is significantly smaller than that to unmatched filaments.
In contrast, the median distances to matched and unmatched DM and gas filaments are broadly similar.

Fig.~\ref{fig:nor_distance} shows the galaxy-to-filament distances normalized by the respective filament radii ($R_{\mathrm{f}}$).
The vertical grey line marks a distance of $1\,R_{\mathrm{f}}$.
Normalizing by the filament width removes the effect of variations in filament thickness and provides a more meaningful measure of a galaxy's location relative to the filament structure, indicating whether galaxies reside within the filament core, near its boundary, or outside the filament.
Overall, SF galaxies are located farther from filaments than all galaxies, consistent with the trends observed in the absolute distance distributions. 
For galaxy filaments, the normalized distances remain systematically larger than those measured with respect to DM and gas filaments. 
In addition, galaxies are generally found closer to matched galaxy filaments than to unmatched galaxy filaments. For both matched and unmatched samples, galaxies are slightly closer to gas filaments than to DM filaments. 

\subsubsection{Stellar mass ($M_{*}$)}
\label{sec:m_star}

In Fig.~\ref{fig:abs_distance}, panels (A1-A3) and (B1-B3) show the stellar mass ($M_{*}$) as a function of the absolute distance to filaments for all galaxies and SF galaxies, respectively.
We recover the generally expected result that stellar mass increases with decreasing distance to filament, for all filament types (galaxy, DM, and gas filaments) \citep[e.g.][]{Kraljic+2018,Bulichi+2024}.
When considering all galaxies (panels A1-A3), the trend of stellar mass with filament distance is steeper for DM/gas filaments, as shown in all filaments (first panel) and unmatched filaments (last panel). For matched filaments (middle panel), the trend becomes more fluctuating due to the limited sample size.
When considering only SF galaxies (panels B1-B3), there exists a steeper trend for all filament types, but particularly galaxy filaments. 

\subsubsection{Specific star formation rate residuals ($\Delta \mathrm{sSFR}$)}

We compute sSFR residuals for 5066 SF galaxies, defined as the offset from the median stellar mass--sSFR relation. This relation is derived from 5206 SF galaxies, including those residing in galaxy clusters. By removing the dominant dependence of sSFR on stellar mass, the residuals provide a cleaner measure of the relationship between sSFR and distance to filaments.

In Fig.~\ref{fig:abs_distance}, panels C1-C3 show the sSFR residuals ($\Delta \mathrm{sSFR}$) as a function of distance to the three types of filaments, using 5066 SF galaxies.
For galaxy filaments, at fixed stellar mass, the sSFR residuals generally decrease with decreasing distance to the filament spine, although a modest upturn is shown in the innermost bin. 
In contrast, the upturn in the innermost bin is substantially stronger for DM and gas filaments, resulting in a much more significant V-shape relation.
We have verified that the trends in the sSFR residuals around DM and gas filaments remain qualitatively unchanged when varying their adopted cut thresholds. In particular, the enhanced upturn towards the filament spines persists, indicating that this feature is not sensitive to the choice of cut threshold.
As shown in \cite{Jego+2026+SF_galaxies}, when considering SF galaxies, the V-shape trend is obtained by using galaxy filaments.
Fig.~\ref{fig:nor_distance} suggests that this may be happening well inside the filament boundary (i.e., not at the crossing point). 
However, the {\em decrease} in sSFR does seem to be associated with crossing the filament boundary, for all filament types. 
When considering matched filaments only, there is better agreement between the filament types, but this is mostly due to the increased error bars. 
Since the limited simulation volume of TNG50-1 results in a relatively small sample of massive galaxies, we also analyze the SF galaxy sample in TNG100-1, as shown by the dashed black line. TNG100-1 is in broad agreement with TNG50-1 in that neither sees a significant increase of sSFR with decreasing distance to galaxy filaments. 

\subsubsection{Gas metallicity residuals ($\Delta Z_{\mathrm{gas}}$)}

Gas metallicity residuals ($\Delta Z_{\mathrm{gas}}$) for 5066 SF galaxies are calculated relative to the median $M_{*}$--$Z_{\mathrm{gas}}$ relation derived from the full sample of 5206 SF galaxies.
The difference in sample size arises because galaxies located within $R_{200}$ of haloes with $M_{200} > 10^{13}\, \mathrm{M}_{\odot} h^{-1}$ are excluded from the subsequent analysis.
In Fig.~\ref{fig:abs_distance}, panels D1-D3 show the gas metallicity residuals ($\Delta Z_{\mathrm{gas}}$)  for SF galaxies as a function of distance to the three types of filaments.
The gas metallicity--distance relation depends strongly on the choice of filament tracer (galaxy, DM, or gas filaments).
When considering galaxy filaments, we recover the expected result from observations and simulations \citep{Singh+2020,Donnan+2022}. At fixed stellar mass, $Z_{\mathrm{gas}}$ increases with decreasing distance to filaments, although a slight turnover is observed in the outermost bin. This overall trend is consistent across TNG50-1 and TNG100-1, although the median $\Delta Z_{\mathrm{gas}}$ values in the two innermost bins are higher in TNG100-1, likely due to its larger population of massive galaxies.
For the TNG100-1 sample, we restrict the analysis of gas metallicity residuals to galaxies with stellar masses in the range $0.1-1.5 \times 10^{10}\,\mathrm{M}_{\odot}\,h^{-1}$. This selection removes galaxies that significantly deviate from the observed stellar mass-gas metallicity relation (see, e.g. \citealt{Donnan+2022}).
%enabling a more robust assessment of metallicity trends with filament distance. 
However, the trends for DM and gas filaments are opposite to those found for galaxy filaments, indicating that galaxies located closer to DM and gas filaments exhibit lower gas metallicity.
The absence of a metallicity enhancement towards DM and gas filaments, in contrast to the trend found around galaxy filaments, remains unchanged across the different cut thresholds for gas and DM filaments. 
When considering matched filaments (panel D2), we find that galaxies generally exhibit positive $\Delta Z_{\rm gas}$ values. 
Overall, galaxies near matched filaments tend to have higher $\Delta Z_{\rm gas}$ than those near unmatched filaments.

Fig.~\ref{fig:nor_distance} also shows an increasing trend in $\Delta Z_{\rm gas}$ with decreasing normalized distance to the galaxy filament spine. In contrast, for DM and gas filaments, $\Delta Z_{\rm gas}$ decreases toward the filament core within filament width.
The results for all, matched, and unmatched filament samples are broadly consistent with those obtained using the absolute filament distance in Fig.~\ref{fig:abs_distance}, indicating that the observed metallicity trends are robust to the choice of distance normalization. 
Interestingly, the increase in $\Delta Z_{\rm gas}$ with proximity to galaxy filaments seems to be associated with the boundary crossing, while the decrease in $\Delta Z_{\rm gas}$ (for the DM/gas filaments) occurs within the boundary crossing region. 

\subsubsection{Stellar metallicity residuals ($\Delta Z_{\mathrm{star}}$)}

The stellar metallicity--distance relations for all galaxies and SF galaxies are shown in panels E1-E3 and F1-F3 of Figs.~\ref{fig:abs_distance} and \ref{fig:nor_distance}. 
As shown in panels E1-E3 of Fig.~\ref{fig:abs_distance}, at fixed stellar mass, galaxies located closer to galaxy filaments exhibit higher stellar metallicity. For DM and gas filaments, although the trend is quite flat in the innermost region, stellar metallicity generally increases towards the filament spine at larger distances. 
When only matched filaments are considered, all three types of filaments show a similar increase in stellar metallicity with decreasing distance. 
Although the trends are relatively noisy, galaxies located near matched filaments generally exhibit higher stellar metallicity than those near unmatched filaments.
The trend in TNG100-1 is broadly consistent with that in TNG50-1, although the median values are systematically higher in the inner bins. This difference is likely caused by the larger population of massive galaxies in TNG100-1. 

As shown in panels F1-F3, where only SF galaxies are considered, a similar increasing trend is also observed for matched filaments. When considering all filaments, we find that the increasing trend becomes weaker compared to panels E1-E3 for galaxy filaments. In contrast, for DM and gas filaments, the decline in the innermost bin becomes more pronounced compared to panels E1-E3.
For SF galaxies, the decrease in stellar metallicity towards the innermost regions of DM and gas filaments remains qualitatively unchanged across the different cut thresholds. When all galaxies are considered, however, the median stellar metallicity in the innermost bin increases with increasing cut threshold. This increase remains much shallower than what is observed with galaxy filaments and is primarily driven by quenched galaxies, which tend to have higher stellar metallicities and are preferentially associated with denser filaments, as is also the case for using only matched filaments. 
In Fig.~\ref{fig:nor_distance}, for galaxy filaments, the increasing trend becomes steeper  within the filament boundary. For DM and gas filaments, the decreasing trend also exists within the filament boundary.

\section{Discussion and Conclusions}
\label{sec:discussion}

Filaments form the backbone of the cosmic web and play a fundamental role in the formation and evolution of galaxies. In this work, using the TNG50-1 simulation at $z=0$, we identify filaments with the \texttt{DisPerSE} algorithm. 
Filaments traced by DM, gas, and subhaloes are extracted from their respective density fields, while galaxy filaments are identified directly from the discrete galaxy distribution 
using the Delaunay tessellation.
We systematically investigate the properties of filaments traced by different matter components, exploring the effects of cut thresholds, grid resolutions, smoothing scales, and filament environments (nodes, saddles, and in between regions). 
We further classify filaments into matched and unmatched samples based on their critical points and spatial distributions. Finally, we examine how galaxy properties vary with distance to filaments, focusing on stellar mass, SFR, gas metallicity, and stellar metallicity.
Our main findings can be summarized as follows:

\subsection{Filament properties}
\begin{enumerate}

\item Gas and DM filaments show different radial profiles. 
Gas filaments are systematically wider (Fig.~\ref{fig:width_length}) and display more extended radial profiles, whereas DM filaments are denser and more centrally concentrated (Fig.~\ref{fig:profiles_all_cuts}).

\item The inferred filament properties depend on the adopted cut thresholds, grid resolutions, and smoothing scales. 

\item Filament radial profiles vary significantly across different filament environments. Node regions exhibit the densest and most sharply peaked profiles, whereas saddle regions are characterized by shallower and more extended density distributions. 
Segments situated between nodes and saddles show properties bounded by these two extremes (Fig.~\ref{fig:nsb_profile}).

\item Matched and unmatched filaments show distinct characteristics in terms of their widths, lengths, and radial profiles. Matched filaments are generally wider, shorter, denser, and slightly more extended than unmatched filaments (Figs.~\ref{fig:width}, \ref{fig:length}, and \ref{fig:m_um_profile}).

\end{enumerate}

Gas filaments have systematically more extended radial profiles than DM filaments. This result is consistent with previous studies. 
For example, the radial density profiles presented by \cite{Bahe+2025} show that DM is characterized by a significantly higher and more cuspy central overdensity, while gas is less centrally concentrated and extends to larger radii. 
Lower cut thresholds result in filaments with less dense and slightly less extended radial profiles. (Fig.~\ref{fig:profiles_all_cuts}), while lower grid resolutions result in broader and more cored density distributions (Fig.~\ref{fig:profiles_all_grids}). Increasing the smoothing scale leads to filaments that are both denser and more extended (Fig.~\ref{fig:profiles_all_smooth}). Among the extraction parameters considered, grid resolution has the strongest influence on the inferred filament profiles.

In Fig.~\ref{fig:width_length}, the filament lengths are only slightly larger than their widths, especially for filaments identified from the density fields (subhalo, DM, and gas). However, the filaments appear much longer in the visualization shown in the second row of Fig.~\ref{fig:density_field_with_filaments}. This is because a visually continuous filament can consist of several shorter individual filaments identified by DisPerSE. The distinction between the lengths of individual (raw) filaments and visually joined structures is also discussed in \cite{Bahe+2025}.

The matching fraction differs substantially depending on the tracers used to extract filaments. 
The subhalo, DM, and gas filaments can be matched relatively well, as all three networks are extracted from continuous density fields. 
In contrast, only a small fraction of galaxy filaments can be matched with DM/gas filaments. This is partly related to the limitations of our matching scheme, which relies on the spatial correspondence of critical points to identify matched structures. Given the substantial differences in the complexity of the filamentary networks and the spatial distributions of their critical points across different tracers, establishing direct correspondences between galaxy and DM/gas filaments becomes considerably more challenging. In addition, the discrete and relatively sparse nature of the galaxy distribution may result in incomplete sampling of the underlying density field, particularly in low-density regions where weaker filamentary structures may be difficult to identify. Consequently, the galaxy-based network may not fully capture the underlying large-scale filamentary structure, further limiting the correspondence between galaxy and DM/gas filaments. 

In addition, the better match between subhalo and DM/gas filaments suggests that discrete tracers can still recover the underlying filamentary structure reasonably well, provided that their sampling is sufficiently dense. 
Although not all subhalos host galaxies, this comparison highlights the potential role of tracer abundance in determining the effectiveness of filament identification and matching. 
This further motivates the use of deeper galaxy surveys, which can detect fainter and potentially lower-mass galaxies, providing a denser sampling of the cosmic web and enabling a more complete reconstruction of the underlying filamentary network.

\subsection{Galaxy properties--distance relation}

\begin{enumerate}
\item Galaxy stellar mass increases towards filament spines, with the strength of this trend depending on the choice of filament tracer. When considering all galaxies, DM and gas filaments exhibit steeper mass gradients than galaxy filaments. These trends become even steeper when restricting the sample to only SF galaxies (Fig.~\ref{fig:abs_distance}, panels A and B).
The overall trends are broadly similar for matched and unmatched filaments, remaining robust whether absolute or normalized distances are adopted.

\item For galaxy filaments, the sSFR of SF galaxies generally decreases with decreasing distance to the filament spine. When the normalized distance is adopted, this trend is monotonic, whereas a modest upturn is present in the innermost bin when using the absolute distance. 
For DM/gas filaments, although the trend is broadly consistent with galaxy filaments at large distances, an enhancement of star formation is observed in the innermost regions (Fig.~\ref{fig:abs_distance}, panels C1-C3).
This behaviour is consistently observed for both matched and unmatched filaments.

\item The dependence of gas metallicity on distance varies strongly with the chosen filament tracer. While the gas metallicity of SF galaxies increases towards the spines of galaxy filaments, it exhibits the opposite behaviour around DM and gas filaments (Fig.~\ref{fig:abs_distance}, panels D1--D3). 
For DM and gas filaments, galaxies associated with matched filaments generally exhibit higher gas metallicities than those associated with unmatched filaments. These trends are broadly similar when using either the absolute or normalized filament distance.

\item The stellar metallicity--distance relation depends on both filament tracer and galaxy population. For matched filaments, stellar metallicity increases with decreasing distance. 
For all filaments, the overall increasing trend remains, but a turnover appears for DM/gas filaments. For SF galaxies, the trend becomes substantially weaker (Fig.~\ref{fig:abs_distance}, panels E and F).
\end{enumerate}

Normalizing the distance by the filament width does not qualitatively alter the overall trends, indicating that our main conclusions are robust. 
However, the normalized distance provides a more physically meaningful description by accounting for variations in filament width and distinguishing galaxies located outside, near the boundary of, and within filaments. 
This normalization also reveals subtle differences in the innermost regions. For example, the weak upturn in sSFR around galaxy filaments observed when using the absolute distance becomes less evident after normalization, whereas the enhancement around DM and gas filaments persists. 
This suggests that some environmental effects depend more strongly on a galaxy's position relative to the filament boundary than on its absolute distance from the filament spine.

We recover the observed stellar mass--distance relation \citep[e.g.][]{Kraljic+2018, Hoosain+2024} and find that the trends are tracer-dependent. This trend is present for all three types of filaments and is generally steeper for SF galaxies.
Using the SIMBA simulation, \cite{Bulichi+2024} further investigate the stellar mass--distance relation for central and satellite galaxies separately.
Compared with their results, the relation obtained in our analysis is considerably shallower. A likely explanation is the lack of massive galaxies in the relatively small volume of TNG50-1, which limits the range in stellar mass. 
Therefore, we also use the TNG100-1 simulation and analyze the stellar mass–distance relation for galaxies with $M_{*}>10^{9}\,\mathrm{M}_{\odot}\,h^{-1}$. 
We find that the median stellar masses of all galaxies are systematically higher than those of the SF galaxy sample (Fig.~\ref{fig:tng100_stellar_mass} in Appendix~\ref{appendix:TNG100}).
This is expected, as TNG100-1 contains a substantial population of massive quenched galaxies. 
Despite the larger simulation volume, the stellar mass--distance relation remains relatively shallow. A much steeper relation is recovered only when restricting the sample to central galaxies, suggesting that the inclusion of satellite and quenched galaxies significantly affects the observed trend.

Previous studies in observations and simulations have reported a decrease in sSFR towards filament spines \citep[e.g.][]{Kuutma+2017,Kraljic+2018,Laigle+2018,Hasan+2024}. This trend is consistently detected when all galaxies are considered. In contrast, \citet{Jego+2026+SF_galaxies} investigated SF galaxies using the SIMBA simulation and found a V-shape trend at $z=0$, with a minimum at $\sim0.25$ $\mathrm{cMpc}$ from the filament spine, which they interpret as evidence for resumed accretion in the densest environments. These findings highlight that the previously reported trends could be driven by a population mix effect, largely driven by passive galaxies at $z=0$.
In this work, we investigate the dependence of sSFR on the distance to filament spines for SF galaxies. A clear V-shape trend is observed in DM and gas filaments. For galaxy filaments, this trend only slightly exists when the absolute distance is considered, suggesting that different filament tracers probe distinct physical environments that influence star formation activity. 
Matched and unmatched filaments have distinct densities, which may lead them to play different roles in regulating star formation.
Matched filaments are generally denser structures, more likely associated with quenched environments, whereas unmatched filaments are typically less dense and may be more effective at sustaining or rejuvenating star formation.
For DM and gas filaments, we find that sSFR decreases as galaxies approach the filament boundaries, but increases again toward the filament core. In the innermost radial bin, the median sSFR residual for all DM and gas filaments is slightly positive, whereas it becomes negative for the matched DM and gas filament samples. This behaviour is broadly consistent with the trends observed for galaxy filaments.
Nevertheless, a clear V-shaped trend remains visible for both DM and gas filaments. One possible explanation is that DM and gas filaments trace finer filamentary structures of the cosmic web, which may provide a continuous supply of material that supports ongoing star formation activity.
The distinct behaviors across filament types (even within matched samples) suggest that proximity to the gas or DM filament spine is the key driving factor, irrespective of filament density. However, this interpretation stands in tension with the trends observed for gas metallicity.

The trend of gas metallicity is nearly opposite for DM and gas filaments compared to galaxy filaments. These contrasting trends indicate that different filament tracers may be associated with distinct gas accretion and enrichment processes. Furthermore, the stellar metallicity trend is steeper for the full galaxy sample than for SF galaxies alone, suggesting that the stronger trend observed across all galaxies is primarily driven by the quenched population.

Combining these results with the sSFR residuals, where enhanced star formation is found in the innermost bins of DM and gas filaments, while this enhancement is much weaker for galaxy filaments, suggests that galaxies located in the innermost distance bin of galaxy filaments are, on average, older than those located in the corresponding bins of DM and gas filaments. Consequently, these galaxies exhibit slightly lower SFR and higher stellar metallicity.
In this scenario, the difference in the trends with distance to galaxy or DM/gas filaments is driven by the fact that most of the gas/DM filaments are too low density to be matched to galaxies, and these lower density filaments that are causing the decrease in metallicity. 
Therefore, when considering matched filaments, we are selecting only the densest of the gas/DM filaments, and the trends of three types of filaments are similar.

It should be noted that the matched filament sample is likely biased towards relatively dense regions, where the galaxy distribution provides sufficiently dense sampling to identify corresponding structures. 
Although the matched sample is limited and does not provide a representative census of the full filament population, it allows us to identify corresponding structures in these relatively dense environments. 
This limitation should be taken into account when interpreting our results based on matched filaments, which may not be directly generalisable to the broader filament population.

In summary, our results demonstrate that DM/gas filaments differ systematically from those traced by galaxies, leading to distinct galaxy property--distance relations. 
This indicates that galaxy traced filaments represent only a specific subset of the underlying filamentary network.
We further emphasize that even when the same filament finder, such as \texttt{DisPerSE}, is adopted, different choices of input parameters can lead to variations in the identified filamentary structures and consequently affect the inferred filament properties.
In future work, we will extend our analysis to observational data from the DESI Bright Galaxy Survey, exploring the dependence of the mass--metallicity relation on the cosmic web using data from DESI BGS, providing a direct comparison between simulations and observations.

\section*{Acknowledgements}

The authors gratefully acknowledge the reviewer for constructive comments and valuable suggestions, which have helped improve the quality of this paper. The authors would like to thank the public release of IllustrisTNG data. 
JS acknowledges support of a China Scholarship Council-University of St Andrews Scholarship. RT is supported by the Science and Technologies Facilities Council (STFC, grant number UKRI4102). The authors would like to thank Yannick M. Bahé, Jaime Forero-Romero, Alfie Peter Russell, Holly Seo, Cameron Sharp, Sahyadri Krishna, Zoe Harvey, Vivienne Wild, Claudia Cyganowski, and Wei Liu for helpful discussions.

%%%%%%%%%%%%%%%%%%%%%%%%%%%%%%%%%%%%%%%%%%%%%%%%%%
\section*{Data Availability}
The simulation data used in this work are publicly available from the IllustrisTNG project. 
The filament catalogues used in this study, including those traced by galaxies, DM, gas, and subhaloes, are available on Zenodo at \url{https://doi.org/10.5281/zenodo.25436003}.

%%%%%%%%%%%%%%%%%%%% REFERENCES %%%%%%%%%%%%%%%%%%

\bibliographystyle{mnras}
\bibliography{example} % if your bibtex file is called example.bib

%%%%%%%%%%%%%%%%%%%%%%%%%%%%%%%%%%%%%%%%%%%%%%%%%%

%%%%%%%%%%%%%%%%% APPENDICES %%%%%%%%%%%%%%%%%%%%%

\appendix

\section{Persistence diagrams}
\label{appendix:pd}

\begin{figure*}
    \centering
    \color{black}
    \includegraphics[width=\textwidth]{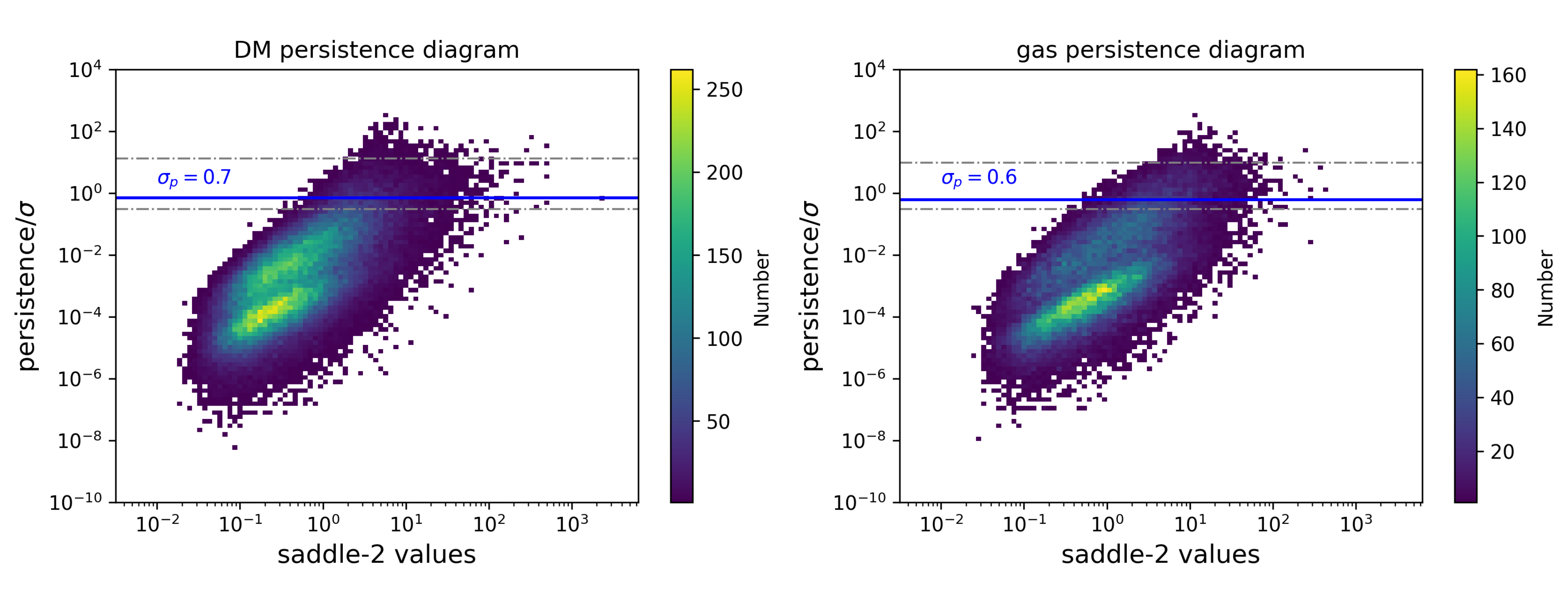}
    \caption{Persistence diagrams for the DM (left) and gas (right). The x-axis shows the fluctuation values at the saddle-2 points, and the y-axis shows the persistence values normalized by the standard deviation $\sigma$ of the corresponding smoothed fluctuation field. The persistence is defined as the difference between the fluctuation values at the node (maximum) and the corresponding 2-saddle point. The blue horizontal solid line indicates the $\sigma_p$ threshold adopted for DM in our analysis. The two grey horizontal dashed lines indicate the highest and lowest $\sigma_p$ values listed in Table 2, corresponding to 13 and 0.3, respectively. The right panel shows the corresponding persistence diagram for the gas component. Both diagrams are constructed from the smoothed $512^3$ fluctuation fields with a smoothing scale of $137\,\mathrm{kpc}\,h^{-1}$.}
    \label{fig:pd_appendix}
\end{figure*}

As shown in Fig.~\ref{fig:pd_appendix}, the persistence diagrams for DM and gas show the saddle-2 fluctuation values as a function of persistence, normalized by the standard deviation of the corresponding smoothed fluctuation field. The adopted $\sigma_p$ values (0.7 for DM and 0.6 for gas) are relatively high and select persistence pairs with both relatively high persistence and saddle-2 fluctuation values. This suggests that the retained structures have significant density contrasts and are unlikely to be spurious structures. There exists a bimodal distribution in the persistence diagrams, with one peak at relatively low persistence and the other at higher persistence. These two populations may reflect structures at different characteristic scales, or a mixture of physical structures and noise-related features. A detailed investigation of the physical origin of the bimodal distribution is beyond the scope of the present work. Nevertheless, our adopted persistence thresholds effectively exclude the low-persistence population and retain the significant structures, supporting the robustness of the identified filaments against spurious features.

\section{Radial profiles of different filament widths}
\label{appendix:Rf_bins}
\begin{figure*}
    \centering
    \color{black}
    \includegraphics[width=0.6\textwidth]{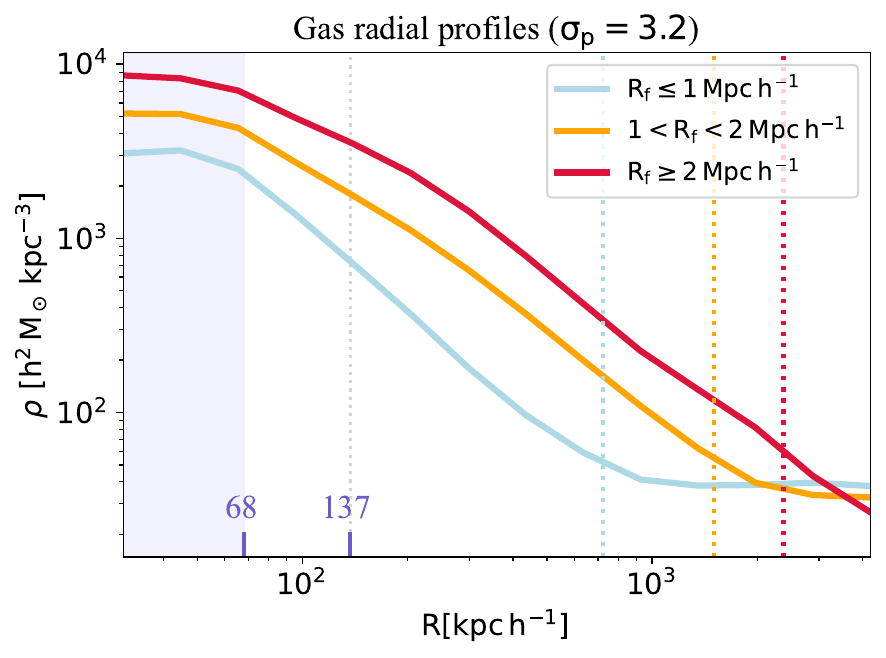}
    \caption{Radial profiles of gas filaments with $\sigma_p=3.2$, divided into three filament width bins: $\mathrm{R_f}\leq 1\,\mathrm{Mpc\,h^{-1}}$ (blue), $1<\mathrm{R_f}< 2\,\mathrm{Mpc\,h^{-1}}$ (orange), and $\mathrm{R_f}\leq 2\,\mathrm{Mpc\,h^{-1}}$ (red). The vertical dotted lines indicate the median filament width in each bin, corresponding to 725, 1500, and 2375 $\mathrm{kpc\,h^{-1}}$, respectively.}
    \label{fig:Rf_bins}
\end{figure*}

Fig.~\ref{fig:Rf_bins} shows the gas radial profiles of gas filaments for $\sigma_p=3.2$, with the filaments divided into three width bins. The filament widths span a relatively broad range, and corresponding radial profiles also show variations across different width bins.

\section{The impact of radial bins}
\label{appendix:different_bins}

\begin{figure*}
    \centering
    \color{black}
    \includegraphics[width=0.95\textwidth]{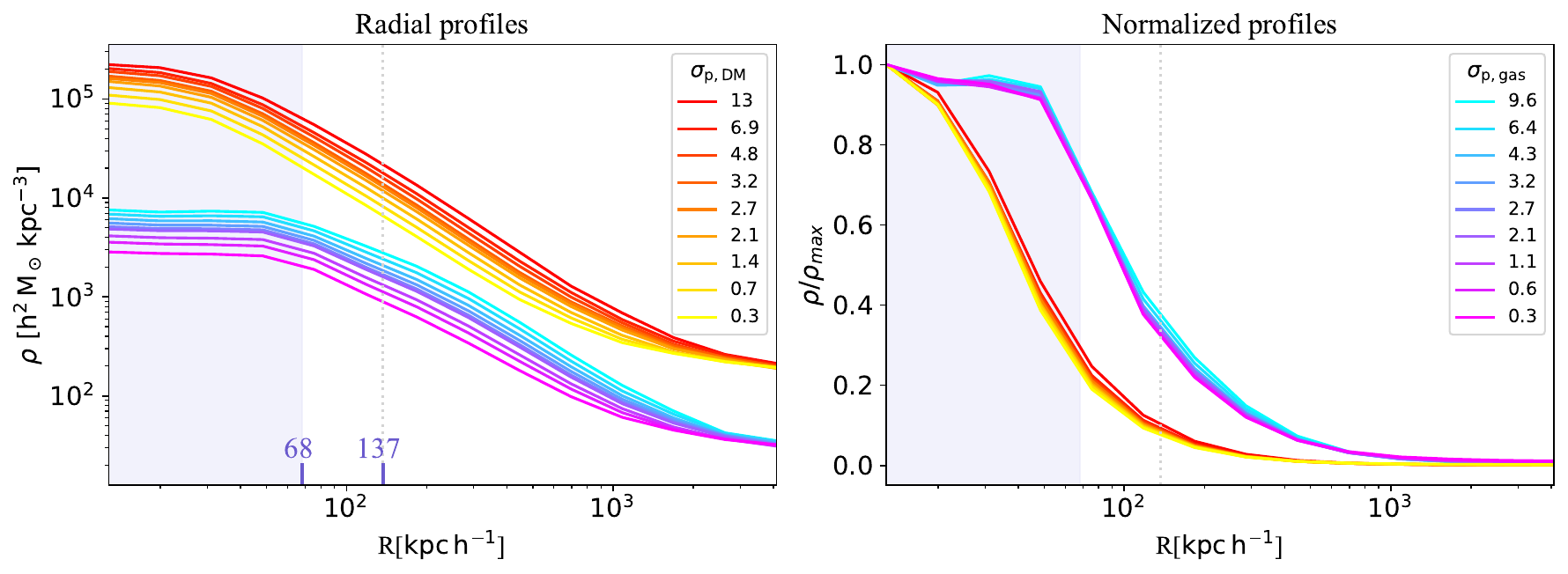}
    \caption{As in Fig.~\ref{fig:profiles_all_cuts}, but with finer radial binning adopted in the central region. Using this finer radial binning, the cusp is resolved into a core.}
    \label{fig:profiles_all_cuts_appendix}
\end{figure*}

In Sect.~\ref{sec:fil_persistence}, we showed the density profiles of gas and DM filaments, which seem to suggest that DM filaments are cusped. Here we present that with finer radial binning, the cusp resolves to a core, as shown in Fig.~\ref{fig:profiles_all_cuts_appendix}. It should be noted, however, that the radial profiles are computed using a downsampled subset (1/100) of DM and gas particles.  Using the full particle set would likely delay the apparent emergence of the central core in the DM profiles, requiring even finer radial bins to resolve it. Achieving such binning is beyond the resolution afforded by our current computation, although it does not represent the intrinsic resolution limit of the simulation itself for DM.

\section{Radial profiles of $\sigma_{\rm p}=2.1$}
\label{appendix:Rf_sigma_p}

\begin{figure*}
    \centering
    \color{black}
    \includegraphics[width=0.95\textwidth]{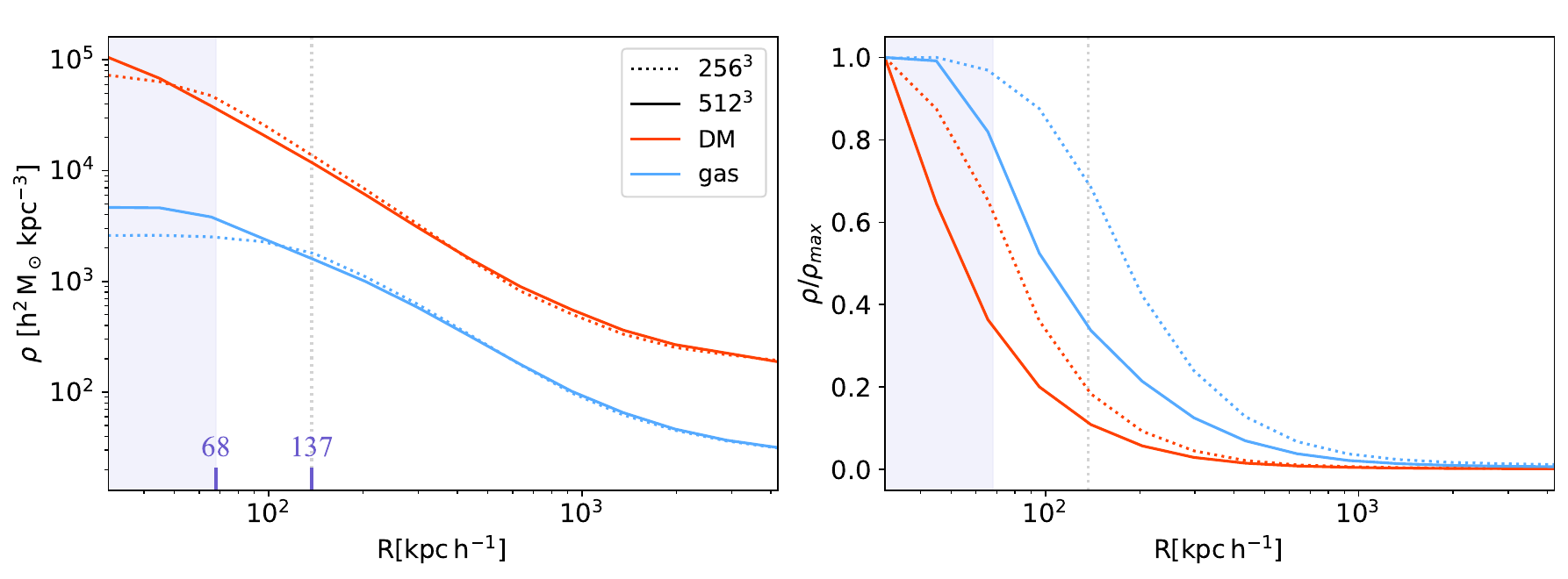}
    \caption{As in Fig.~\ref{fig:profiles_all_grids}, but with higher $\sigma_p=2.1$ for both DM and gas.}
    \label{fig:fig4_appendix}
\end{figure*}

\begin{figure*}
    \centering
    \color{black}
    \includegraphics[width=0.95\textwidth]{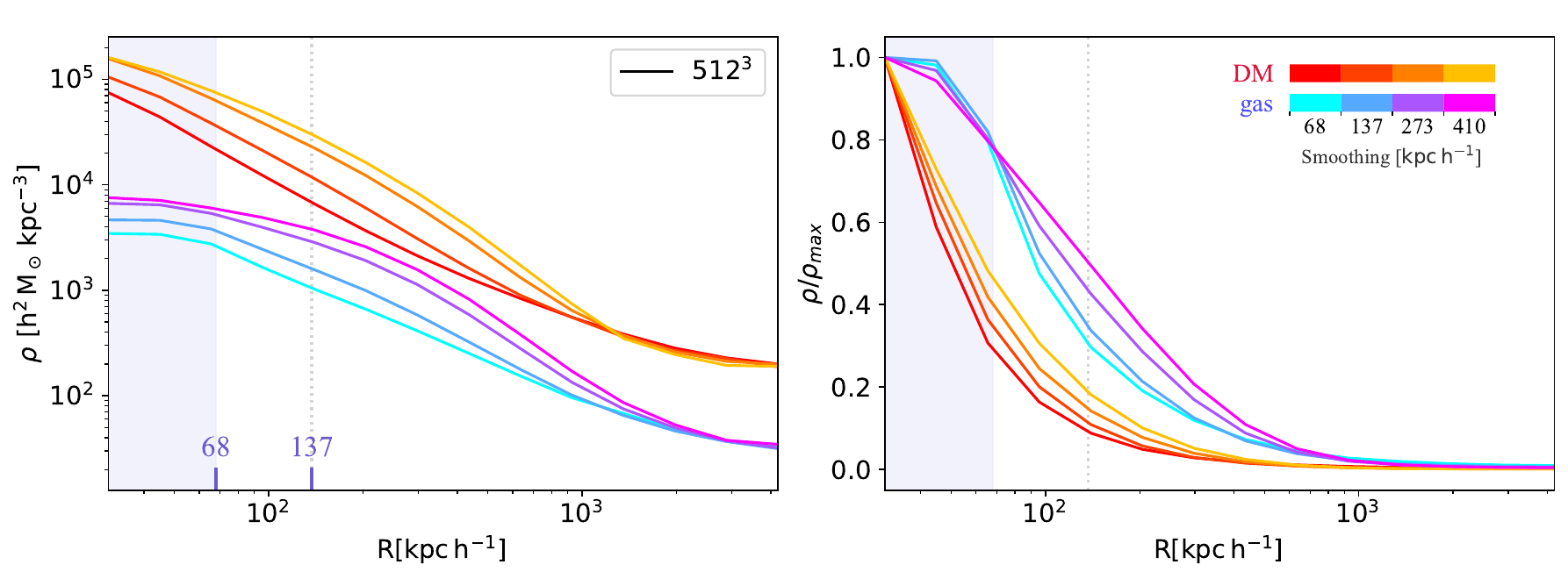}
    \caption{As in Fig.~\ref{fig:profiles_all_smooth}, but with higher $\sigma_p=2.1$ for both DM and gas.}
    \label{fig:fig5_appendix}
\end{figure*}

\begin{figure*}
    \centering
    \color{black}
    \includegraphics[width=0.95\textwidth]{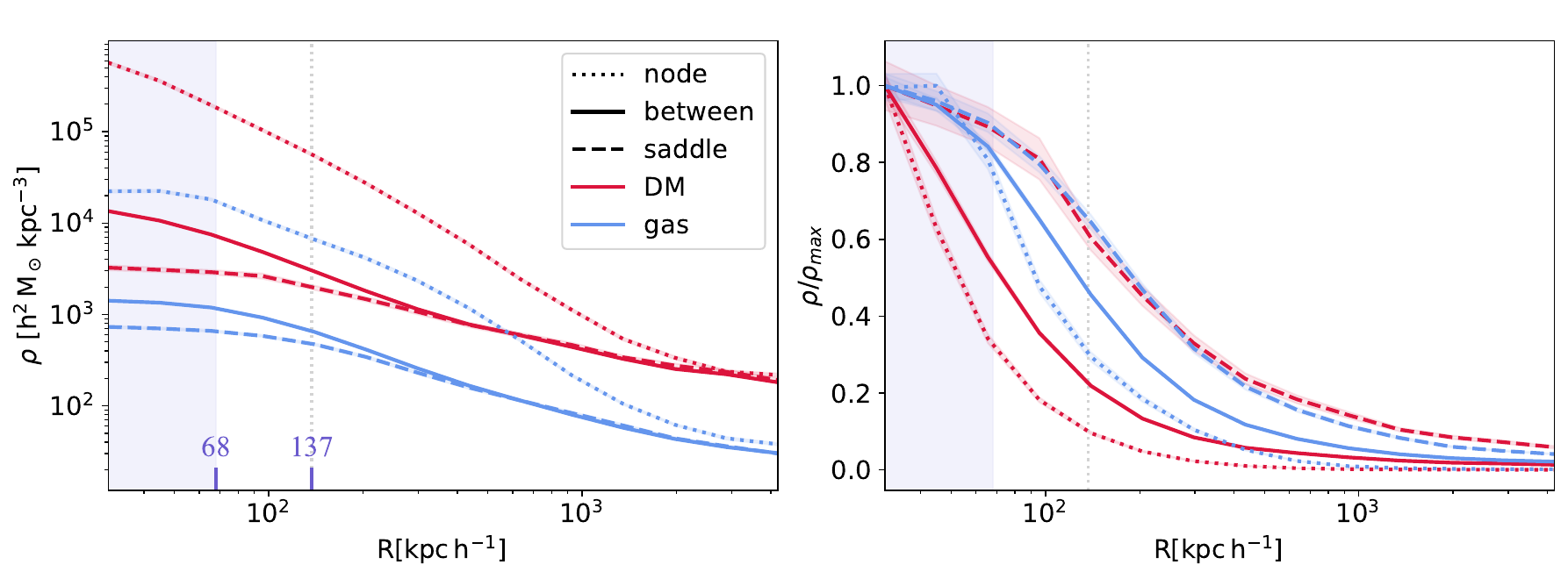}
    \caption{As in Fig.~\ref{fig:nsb_profile}, but with higher $\sigma_p=2.1$ for both DM and gas.}
    \label{fig:fig6_appendix}
\end{figure*}

To further assess the robustness of our results, we have repeated the analyses and replotted Figs.~\ref{fig:profiles_all_grids},~\ref{fig:profiles_all_smooth}, and~\ref{fig:nsb_profile} using a higher persistence threshold of $\sigma_{\rm p}=2.1$ for both the DM and gas filaments (see Figs. \ref{fig:fig4_appendix}, \ref{fig:fig5_appendix}, and \ref{fig:fig6_appendix}). 
The main conclusions remain unchanged: 1) Filaments identified on $256^3$ grids exhibit more extended profiles than those on $512^3$ grids, indicating a non-negligible impact of grid resolution on the inferred radial filament structure; 2) Increasing the smoothing scale yields denser and more extended filaments; 3) Three regions exhibit distinct radial profiles: node regions are the densest and most cuspy, saddle regions are the shallowest and most extended. These results indicate that our results are robust to variations in the adopted persistence threshold.

\section{Stellar mass--distance relation}
\label{appendix:TNG100}
\begin{figure*}
    \centering
    \includegraphics[width=0.6\textwidth]{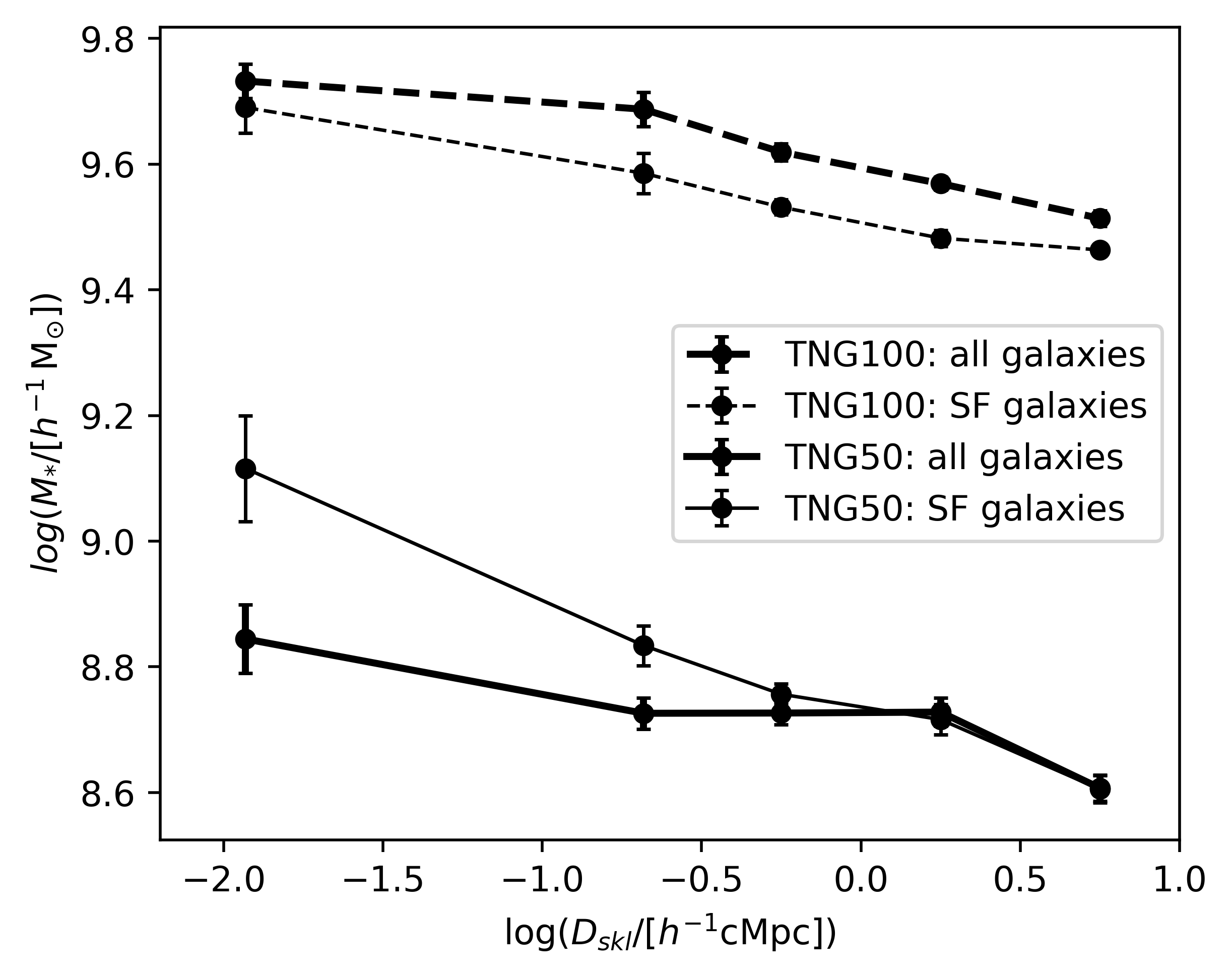}
    \caption{Stellar mass as a function of the absolute distance to galaxy filaments, as in panels A1 and B1 of Fig.~\ref{fig:abs_distance}. Solid and dashed lines represent the TNG50-1 and TNG100-1 simulations, respectively. Thick and thin lines correspond to the all galaxies and SF galaxies, respectively.
    Galaxies with $M_{*}>10^{8}\,\mathrm{M}_{\odot}\,h^{-1}$ and $M_{*}>10^{9}\,\mathrm{M}_{\odot}\,h^{-1}$ are selected from TNG50-1 and TNG100-1. The difference in their trends is mainly driven by the larger population of massive quenched galaxies in TNG100-1.}
    \label{fig:tng100_stellar_mass}
\end{figure*}

In Sect.~\ref{sec:m_star}, we study the stellar mass--distance relation of TNG50-1 galaxies, as shown in Fig.~\ref{fig:abs_distance}, panels (A1-A3) and (B1-B3).
To increase the galaxy sample size, we also analyze galaxies from the TNG100-1 simulation with $M_{*}>10^{9}\,\mathrm{M}_{\odot}\,h^{-1}$. 
As shown in Fig.~\ref{fig:tng100_stellar_mass}, dashed and solid lines indicate TNG100-1 and TNG50-1, respectively. 
Thick and thin lines indicate all galaxies and the SF galaxies, respectively. For TNG100-1, the median stellar masses of all galaxies are higher than those of the SF galaxies since TNG100-1 contains a substantial population of massive quenched galaxies.

% Don't change these lines
\bsp	% typesetting comment
\label{lastpage}
\end{document}